\documentclass[a4paper,11pt]{article}
\usepackage{jheppub}
\usepackage{amsmath,amssymb,mathtools,bm}
\usepackage{tikz}
\usepackage{booktabs}
\usepackage{array}
\usepackage{microtype}
\usepackage{slashed}
\usepackage{lineno}
\usepackage{mathrsfs}
\usepackage{amsmath,amssymb}
\usetikzlibrary{arrows.meta}
\usepackage{orcidlink}

\allowdisplaybreaks

\newcommand{\Tr}{\operatorname{Tr}}
\newcommand{\tr}{\operatorname{tr}}

\newcommand{\cO}{\mathcal O}

\newcommand{\Swh}{\mathcal S}
\newcommand{\ompa}{\omega_{\parallel}}
\newcommand{\ompe}{\omega_{\perp}}
\newcommand{\Rop}{\mathfrak R}
\newcommand{\Hang}{H_{\mathrm{ang}}}
\makeatletter
\renewcommand{\@fpheader}{}
\makeatother

\begin{document}

\title{From $Z$ to $b$: rotating defect partition functions and Weyl anomalies}


\author[a]{Jyotirmoy Mukherjee\,\orcidlink{0000-0002-1822-2264}}

\affiliation[a]{Department of Mathematics, King's College London, Strand, London WC2R 2LS, United Kingdom}

\emailAdd{jyotirmoy.mukherjee@kcl.ac.uk}

\author[b]{Pabitra Ray\,\orcidlink{0000-0002-5553-7003}}
\emailAdd{raypabitra96@gmail.com}
\affiliation[a,b]{Department of Theoretical Physics, Tata Institute of Fundamental Research, Homi Bhabha Rd, Mumbai 400005, India}

\abstract{
We study the high-temperature rotating defect partition function $Z_{\rm def}^{D}$ of four-dimensional conformal field theories in the presence of a two-dimensional conformal surface defect wrapping a great circle of $S^3$. Using the Weyl-covariant formalism, we construct the parity-even local defect thermal effective action and show that its scalar structures at arbitrary derivative order are generated by a finite number of independent Weyl-invariant quantities. This allows us to identify a $\mathbb Z_2$ operation $\mathfrak R$ relating the thermal and angular parameters, under which the Weyl-invariant contribution to $\ln Z_{\rm def}^{D}/\beta$ changes sign, while the contribution from the defect Euler anomaly remains invariant. Within the local high-temperature expansion, this leads to an infinite family of universal linear relations among the angular expansion coefficients and a prescription for extracting the defect Euler anomaly coefficient $b$ through the relation $b=-6(1+\mathfrak R)\circ\left(\ln Z_{\rm def}^{D}/\beta\right)$. We test the anomaly-extraction formula for regular and singular free-scalar monodromy defects and establish the exact holographic realization of the $\mathbb Z_2$ relation in the doubly rotating Kerr--AdS$_5$ black hole background.
}

\maketitle
\section{Introduction}
\label{sec:introduction}

The thermal partition function $Z$ of conformal field theory (CFT) on $S^3$ is a quantity of great interest. It has an interpretation in terms of counting the local operators using the state operator map. The quantity $Z$ on $S^1\times S^3$ is defined as follows:
\begin{equation}\label{bulkpartitiion}
	Z(\beta;\omega_1,\omega_2)={\rm{Tr}}_{\mathscr{H}_{\rm CFT}} \exp\!\big[-\beta\big(D-\omega_1J_1-\omega_2J_2\big)\big]~,
\end{equation}
where $\mathscr{H}_{\rm CFT}$ is the Hilbert space of the conformal field theory on $S^3$. Here $D$ is the dilatation generator, normalized to annihilate the vacuum and $\beta$ is the inverse temperature. The two chemical potentials $\omega_1$ and $\omega_2$ are the angular velocities associated with rotations generated by $J_1$ and $J_2$ in the two commuting orthogonal planes of $\mathbb{R}^4$ in which $S^3$ is embedded.

The presence of a conformal defect in a CFT introduces additional conformal data associated with the defect~\cite{Billo:Defects,Herzog:TwoPoint}. For instance, the two-dimensional conformal defects in four dimensions include monodromy defects in free field theories and surface operators in $\mathcal N=4$ super Yang--Mills theory~\cite{Bianchi:2021Monodromy,Gukov:Ramification,Drukker:SurfaceOperators}. In the presence of a two-dimensional conformal defect $\mathcal W_\Sigma$, the parity-even contribution of the defect to the Weyl anomaly is given by\cite{Henningson:1999xi,Graham:1999pm, Schwimmer:2008yh}
\begin{equation}
	\label{eq:defectanomalyintro}
	\langle T^\mu{}_\mu\rangle_{\rm def}
	=
	-\frac{\delta_{\mathcal W_\Sigma}}{24\pi}
	\left(
	bR_{\mathcal W_\Sigma}
	+d_1\mathring K_{~ab}^{i}\mathring K^{~ab}_i
	-d_2W_{ab}^{~~ab}
	\right)~,
\end{equation}
where $R_{\mathcal W_\Sigma}$ is the intrinsic Ricci scalar of the defect, $\mathring K^i_{~ab}$ is its traceless extrinsic curvature, $W_{ab}^{~~ab}$ is the double trace of the pullback of the ambient Weyl tensor and $\delta_{\mathcal W_\Sigma}$ is the covariant delta function supported on the defect~\cite{Graham:1999pm,Jensen:2018Entropy,Jensen:2015swa}. The coefficient $b$ is of particular interest in the context of renormalization group flow. For defect RG flows under which the bulk theory remains critical, the defect coefficient $b$ cannot increase \cite{Jensen:2015swa}, i.e., $b_{\rm UV} \geq b_{\rm IR}$,
as shown  along the lines of the proof of the
$a$-theorem~\cite{Komargodski:RGFlows}. More recently, a stronger version of the defect $b$-theorem,
including a gradient formula, was established in
\cite{Jensen:2026vxb}. The defect anomaly coefficients have been studied using spherical defect free energies, entanglement entropy, stress-tensor correlation functions, supersymmetric localization and $b$-extremization~\cite{Shachar:SphericalDefects,Jensen:2018Entropy,Diatlyk:DefectAnomalies,Chalabi:CentralCharges,Wang:2020xkc}. Their dependence on exactly marginal bulk couplings has also been investigated in~\cite{Herzog:MarginalCouplings,Bianchi:MarginalDeformations}.

The study of conformal defects at finite temperature provides another approach to understanding defect CFT data and their relation to thermodynamic observables~\cite{Barrat:2024ThermalDefects,Artico:2026ThermalDefects}.
In this paper, we study the high-temperature expansion of the rotating partition function of a four-dimensional CFT in the presence of a two-dimensional conformal defect, using thermal effective field theory \cite{Banerjee:2012iz, Jensen:2012jh, Jensen:2012Grav, Benjamin:2023, Anand:2025Semi, Advant:2026Ztoa, Advant:2026zft, Komargodski:2026ain,Mukherjee:2026dfu, Mukherjee:2026npk}. We introduce the defect along a great circle $\Sigma$ of $S^3$ \cite{Li:2026udh}, such that its Euclidean worldvolume is given by $\mathcal W_\Sigma=S^1\times\Sigma$. The presence of the defect breaks the rotational symmetry of $S^3$ from $SO(4)$ to $SO(2)_\parallel\times SO(2)_\perp$, corresponding to rotations along the defect and in the plane transverse to it, respectively. We denote the corresponding angular momenta by $J_\parallel$ and $J_\perp$, and their associated chemical potentials by $\omega_\parallel$ and $\omega_\perp$. The quantity of interest in this paper is the ratio of the partition functions in the presence and absence of the defect, which we denote by $Z_{\rm def}^{D}\big(\beta;\omega_\parallel,\omega_\perp\big)$. By the state-operator correspondence, this quantity is determined by the scaling dimensions and spins of the local operators of the theory in the presence and absence of the defect. Our aim is to extract the defect Weyl anomaly coefficient $b$ from the  partition function itself. For ordinary four-dimensional CFTs, it was shown in~\cite{Advant:2026Ztoa} that the bulk Euler anomaly coefficient $a$ can be extracted from the angular dependence of the term linear in $\beta$ in the high-temperature expansion of $\ln Z$. A relation valid to all orders in the local thermal expansion was subsequently obtained in~\cite{Advant:2026zft}. 

We construct the local Weyl-invariant thermal effective action in the presence of the great-circle defect, keeping both the angular velocities $\omega_\parallel$ and $\omega_\perp$ arbitrary. We show that, on this background, all parity-even Weyl-invariant scalars appearing in the local thermal effective action can be expressed in terms of three independent scalar structures. Two of these structures appear at the two-derivative order, while the third appears at the four-derivative order. This allows us to write the angular dependence of the local defect partition function at an arbitrary order in the derivative expansion. We find that the resulting partition function has a simple transformation property under a $\mathbb Z_2$ operation $\mathfrak R$, which exchanges $\beta$ and $\beta\omega_\parallel$ while keeping $\beta\omega_\perp$ fixed. Under this operation, the Weyl-invariant contribution to $\ln Z_{\rm def}^{D}/\beta$ changes sign, independently of the coefficients appearing in the thermal effective action. On the other hand, the partition function defined in terms of the dilatation generator differs from the thermal path integral on the cylinder by a contribution proportional to the defect Casimir energy, which in the canonical scheme is given by $-b/12$~\cite{Zhou:2026rph}. Combining these effects, we find that $Z_{\rm def}^{D}$ satisfies the following relation within the local high-temperature expansion:
\begin{equation}
	\label{eq:mainintro}
	(1+\mathfrak R)\circ
	\left[\frac{\ln Z_{\rm def}^{D}}{\beta}\right]
	=-\frac{b}{6}~.
\end{equation}
This is the main results of this paper. The operation $(1+\mathfrak R)$ eliminates all the parity-even Weyl-invariant contributions at every order in the local high-temperature expansion, leaving only the contribution of the defect Euler anomaly. An immediate consequence of this relation is a prescription for extracting $b$ by analytically continuing the angular velocity along the defect to an imaginary value. In particular, at $\omega_\parallel=i$ and $\omega_\perp=0$, we obtain
\begin{equation}
	\label{eq:mainintroimaginary}
	b=-12
	\ln Z_{\rm def}^{D}(\beta;i,0)
	\Big|_{\beta^1}~,
\end{equation}
where the right-hand side denotes $-12$ times the coefficient of $\beta$ in the high-temperature expansion of the defect partition function. Thus, although the worldvolume of the great-circle defect is intrinsically flat, its Euler anomaly coefficient can be extracted from the rotating partition function. The relations \eqref{eq:mainintro} and \eqref{eq:mainintroimaginary} follow from the local thermal effective action. Their application to the full microscopic partition function requires that possible nonlocal contributions do not affect the corresponding projections. We verify our results by explicitly evaluating the rotating partition functions of free scalar monodromy defects with both regular and singular boundary conditions. We also provide a holographic check by studying a probe surface defect in the doubly rotating Kerr--AdS$_5$ background, where the relation \eqref{eq:mainintro} is verified exactly on the analytically continued classical saddle.

The paper is organized as follows. In section~\ref{sec:geometry}, we describe the geometry of the rotating surface defect and introduce the relevant defect partition functions. In section~\ref{sec:weylcov}, we construct the Weyl-invariant defect thermal effective action. In section~\ref{sec:loworders}, we evaluate the local Weyl-invariant scalars and obtain the analytic form of the local defect partition function. In section~\ref{sec:z2structure}, we derive the $\mathbb Z_2$ relation between the temperature and the angular velocities. In section~\ref{sec:anomaly}, we discuss the contribution of the defect Weyl anomaly to the rotating partition function. In section~\ref{sec:main}, we combine these results to obtain different prescriptions for extracting the defect anomaly coefficient $b$. In section~\ref{sec:checks}, we verify our results using free scalar monodromy defects and a holographic surface defect. The proof of the completeness of the Weyl-invariant scalar structures is presented in appendix~\ref{app:finite}.

\paragraph{Note added.}
While preparing this manuscript, the work \cite{Nakayama:2026tez}
appeared, which overlaps with our anomaly-extraction formula in \eqref{eq:derivativeb}. Our analysis goes beyond the two-derivative order by classifying local Weyl-invariant structures at arbitrary derivative order and establishing an all-orders $\mathbb Z_2$ relation and the associated algebraic constraints.
\section{Rotating partition function in the presence of a surface defect}
\label{sec:geometry}

Let us now consider the thermal partition function introduced in \eqref{bulkpartitiion} in the presence of a two-dimensional conformal surface defect. We introduce the defect along a great circle $\Sigma$ of $S^3$, such that its Euclidean worldvolume is given by $S^1\times\Sigma$. The presence of the defect distinguishes the two rotation planes of $\mathbb{R}^4$ in which $S^3$ is embedded. In particular, the $SO(4)$ rotational symmetry of $S^3$ is broken to
\begin{equation}
    SO(2)_{\parallel}\times SO(2)_{\perp}~,
\end{equation}
where $SO(2)_{\parallel}$ corresponds to rotations along the defect circle, while $SO(2)_{\perp}$ corresponds to rotations in the plane transverse to the defect. We denote the generators of these rotations by $J_{\parallel}$ and $J_{\perp}$ and the corresponding angular velocities by $\omega_{\parallel}$ and $\omega_{\perp}$, respectively. In the following, we first describe the geometry of the rotating thermal background in the presence of the defect and then define the corresponding defect partition function.

\subsection{Geometry and thermal identification}

The Euclidean metric on the manifold $S^1\times S^3$ is the following
\begin{equation}
\label{eq:roundmetric}
ds^2=d\tau^2+d\theta^2+\cos^2\theta\,d\phi^2+\sin^2\theta\,d\psi^2~,
\end{equation}
with the static identification
\begin{equation}
\tau\sim\tau+\beta~.
\end{equation}
Here $\tau$ is the coordinate of $S^1$. The radius of $S^3$ is set to one throughout and $(\theta,\phi,\psi)$ are the three coordinates.\footnote{In the embedding space $\mathbb{R}^4$ coordinates $(x_1,x_2,y_1,y_2)$, we have the following relations
\begin{equation}
\begin{aligned}
x_1 &= \cos\theta\,\cos\phi~,& \qquad &
x_2 = \cos\theta\,\sin\phi~, \\
y_1 &= \sin\theta\,\cos\psi~,& \qquad &
y_2 = \sin\theta\,\sin\psi~.    
\end{aligned}    
\end{equation}
In these conventions, the defect $\Sigma$ lies on the $(x_1,x_2)$ plane. The $SO(2)_{\parallel}$ action is a rotation on this plane which shifts the angle $\phi$. It is generated by the vector $\partial_{\phi}$. The $(y_1,y_2)$ plane is perpendicular to the $(x_1,x_2)$ plane. The other $SO(2)_{\perp}$ action is a rotation on this plane which shifts the angle $\psi$. It is generated by the vector $\partial_{\psi}$.} The coordinate ranges are $0\leq\theta\leq\frac{\pi}{2}$ and $0\leq\phi,\psi\leq2\pi$.




\noindent We place the surface defect $\Sigma$ such that it wraps around the great circle defined by
\begin{equation}
\label{eq:defectlocation}
\Sigma:\qquad\theta=0~.
\end{equation}
Its Euclidean worldvolume $S^1\times\Sigma$ is parameterized by the coordinates $(\tau,\phi)$. The angle $\phi$ is the coordinate on the defect circle. Near the defect the normal two-plane\footnote{In the limit $\theta\to 0$, the coordinates $(y_1,y_2)$
locally describe the normal plane. We can think of them as Fermi-type normal coordinates in the language of differential geometry.} is conveniently described by
\begin{equation}
y_1=\theta\cos\psi~,\qquad y_2=\theta\sin\psi~.
\end{equation}
It is easy to see that the following vector generates rotation in the normal plane
\begin{equation}\label{eq:perp_basis}
\partial_\psi=-y_2\partial_{y_1}+y_1\partial_{y_2}~.
\end{equation}
The rotating thermal identification is therefore
\begin{equation}
\label{eq:thermalidentification}
(\tau,\phi,\psi)
\sim
\left(
\tau+\beta,\phi-i\beta\ompa,\psi-i\beta\ompe
\right)~,
\end{equation}
where the chemical potentials  $\omega_{\parallel}$ and $\omega_{\perp}$ were introduced earlier. The thermal identification vector is given by
\begin{equation}
\label{eq:vdef}
v
\equiv
\beta\!
\left(
\partial_\tau-i\ompa\partial_\phi-i\ompe\partial_\psi
\right)~.
\end{equation}
We take $v^\mu$ to be invariant under Weyl transformations. Its norm is
\begin{equation}
\label{eq:v2}
v^2
=
\beta^2 f(\theta)~,
\qquad
f(\theta)
\equiv
\left(
1-\ompa^2\cos^2\theta-\ompe^2\sin^2\theta
\right)~.
\end{equation}
On the defect, i.e, $\theta=0$
\begin{equation}
\label{eq:v2defect}
v^2\Big|_\Sigma
=
\beta^2\big(1-\ompa^2\big)~.
\end{equation}
We can see that the above object is independent of $\omega_{\perp}$ because on the defect $\Sigma$, the basis vector $\partial_{\psi}$ vanishes on the defect\,($y_i=0$) according to \eqref{eq:perp_basis}.

Let us also write the metric in coordinates adapted to the defect, with $\sigma^a\equiv(\tau,\phi)$ denoting the coordinates along the defect worldvolume and $y_i$ denoting the transverse coordinates. In a neighbourhood of the defect, the metric \eqref{eq:roundmetric} takes the form
\begin{equation}
ds^2=d\tau^2+\left(1-y_i y_i+\mathcal O\big(y^4\big)\right)d\phi^2
+\left(\delta_{ij}+\mathcal O\big(y^2\big)\right)dy_i dy_j~.
\end{equation}
Since the metric contains no term linear in the transverse coordinates, the extrinsic curvature of the defect vanishes,
\begin{equation}
K^i{}_{ab}=\frac12\partial_{y_i}g_{ab}\Big|_{y_i=0}=0~.
\end{equation}
This is a consequence of choosing the defect along a great circle of $S^3$, which is a totally geodesic submanifold. Moreover, the induced metric on the defect worldvolume is $\gamma_{ab}=\delta_{ab}$, and hence its intrinsic Ricci scalar also vanishes,
\begin{equation}
R_{\mathcal W_\Sigma}=0~.
\end{equation}
Let us now consider the connection associated with rotations of the two orthonormal normal vectors $n_i=\partial_{y_i}\big|_\Sigma$. The corresponding normal connection is defined as
\begin{equation}
A_a^{\perp\,ij}\equiv n^i_{~\mu}\nabla_a n^{j\mu}~,
\end{equation}
where $\nabla_a$ denotes the pullback of the ambient covariant derivative along the defect. In the adapted coordinates, we have
\begin{equation}
\nabla_a n^{j\mu}\Big|_\Sigma
=\Gamma^\mu{}_{aj}\Big|_\Sigma=0~,
\end{equation}
since the tangent--normal components of the metric vanish and the first derivatives of the metric vanish on the defect. Consequently, $A_a^{\perp\,ij}=0$ in this local normal frame. The curvature associated with the normal connection is defined as
\begin{equation}
\mathcal F^\perp{}_{ab}{}^{ij}
=\partial_a A_b^{\perp\,ij}
-\partial_b A_a^{\perp\,ij}
+A_a^{\perp\,ik}A_b^{\perp\,kj}
-A_b^{\perp\,ik}A_a^{\perp\,kj}~,
\end{equation}
which also vanishes on the defect. Thus, the geometric data associated with the great-circle embedding satisfy
\begin{equation}
\label{eq:defectgeomzero}
R_{\mathcal W_\Sigma}=0~,\qquad
K^i{}_{ab}=0~,\qquad
\mathcal F^\perp{}_{ab}{}^{ij}=0~.
\end{equation}
\subsection{Defect partition functions}

Let us introduce three related partition functions that will be relevant to our discussion. The first is the bulk-subtracted defect partition function defined in terms of the dilatation generator,
\begin{equation}
\label{eq:ZD}
Z_{\rm def}^{D}\big(\beta;\ompa,\ompe\big)
\equiv
\frac{\Tr_{\mathscr{H}_\Sigma}\exp\!\left[-\beta\!\left(D-\ompa J_\parallel-\ompe J_\perp\right)\right]}{\Tr_{\mathscr{H}_{\rm CFT}}\exp\!\left[-\beta\!\left(D-\ompa J_\parallel-\ompe J_\perp\right)\right]}~,
\end{equation}
where $\mathscr{H}_{\Sigma}$ and $\mathscr{H}_{\rm CFT}$ denote the Hilbert spaces of the CFT on $S^3$ in the presence and absence of the defect, respectively. The traces in \eqref{eq:ZD} have an operator-counting interpretation in the context of the state-operator correspondence.

The second quantity, $Z_{\rm def}^{\rm round}$, is the bulk-subtracted Euclidean path integral on the rotating round cylinder. As in the case of an ordinary CFT, the Hamiltonian on the cylinder differs from the dilatation generator by the vacuum energy. Therefore, the two partition functions are related by
\begin{equation}
\label{eq:trace-round}
\ln Z_{\rm def}^{D}=\ln Z_{\rm def}^{\rm round}+\beta E_{\rm def}~,
\end{equation}
where $E_{\rm def}$ is the difference between the cylinder vacuum energies in the presence and absence of the defect. It may also be obtained from the defect-subtracted expectation value of the cylinder stress tensor, including the defect-supported contact terms required by the Ward identities \cite{Jensen:2018Entropy,Bianchi:2021Monodromy}.

Although $E_{\rm def}$ and $\ln Z_{\rm def}^{\rm round}$ depend on the choice of finite local counterterms, their shifts cancel in \eqref{eq:trace-round}, leaving $Z_{\rm def}^{D}$ independent of the renormalization scheme. Throughout this paper, we work in a scheme in which the trivial Weyl anomaly terms are absent. In this scheme, the defect vacuum energy is given by \cite{Zhou:2026rph}
\begin{equation}
E_{\rm def}=-\frac{b}{12}~,
\end{equation}
with no contribution from the other two defect anomaly coefficients $d_1$ and $d_2$. We will discuss this result and its scheme dependence in section~\ref{sec:anomaly}.

The third quantity, $Z_{\rm def}^{\rm rot}$, is the Weyl-invariant rotating thermal functional constructed from the Weyl-invariant data associated with $v^\mu$ and the defect geometry, in direct analogy with the bulk thermal EFT of \cite{Advant:2026Ztoa}. In general, $Z_{\rm def}^{\rm round}$ and $Z_{\rm def}^{\rm rot}$ can differ by a finite Wess--Zumino functional associated with the Weyl transformation between the round and optical frames.\footnote{See subsection~\ref{sec:roundrot} for the definition of the optical frame.} We will show in subsection~\ref{sec:roundrot} that this contribution vanishes for the great-circle defect in our choice of renormalization scheme. Thus, the defect anomaly enters $Z_{\rm def}^{D}$ through the vacuum energy $E_{\rm def}$ in \eqref{eq:trace-round}.
\section{Weyl-invariant defect thermal effective action}
\label{sec:weylcov}

At high temperatures, we can describe the CFT on $S^1_\beta\times S^3$ in terms of a thermally reduced theory on $S^3$ by integrating out the modes with masses of the order of $\beta^{-1}$ \cite{Banerjee:2012iz,Benjamin:2023,Allameh:2024qqp}. In the presence of a two-dimensional surface defect wrapping the thermal circle and the great circle $\Sigma$, the thermal reduction can be understood as
\begin{equation}
\begin{aligned}
S^1_\beta\times S^3 \longrightarrow S^3~,\qquad
S^1_\beta\times\Sigma \longrightarrow \Sigma~.
\end{aligned}
\end{equation}
Thus, the thermally reduced theory is a three-dimensional theory in the presence of a one-dimensional line defect. Assuming that the reduced theory is gapped, including the sector associated with the defect, integrating out the massive modes gives rise to a local derivative expansion in the background geometric data \cite{Banerjee:2012iz, Benjamin:2023, Anand:2025Semi, Advant:2026Ztoa, Advant:2026zft}. In addition to the usual bulk terms, the effective action now contains terms localized on the defect. Since we are interested in the bulk-subtracted partition function, we will only consider the latter contribution.\footnote{If the thermal theory contains unscreened massless modes or other genuinely long-range degrees of freedom, the defect partition function can in general contain nonlocal contributions which are not captured by a local derivative expansion. In this work we restrict ourselves to CFTs for which the defect sector admits a local high-temperature expansion. The detailed discussions on this can be found in \cite{Anand:2025Semi}.}

Denoting the Euclidean defect worldvolume by
\begin{equation}\label{def:world_volume}
\mathcal W_\Sigma
\equiv
S^1\times\Sigma~,
\end{equation}
with coordinates $\sigma^a$, the local Weyl-invariant rotating defect functional takes the form
\begin{equation}\label{zrotloc}
\ln  Z_{\rm def}^{\rm rot,loc}
=
\int_{\mathcal W_\Sigma}
d^2\sigma\,
\frac{\sqrt{\gamma}}{v^2}\,
\mathcal I_\Sigma~,
\end{equation}
where $\gamma_{ab}$ is the induced metric on the defect worldvolume and $\mathcal I_\Sigma$ is a local diffeomorphism- and Weyl-invariant scalar constructed from $v^\mu$, its Weyl-covariant derivatives, the Weyl-covariant curvature and the defect projectors, which we will construct explicitly in \ref{ww1} and \ref{ww2}.

\subsection{Weyl weights and the thermal vector}\label{ww1}

In this section, we will construct the local Weyl-invariant scalar function $\mathcal I_\Sigma$ appearing in \eqref{zrotloc}. Let us first briefly review the Weyl-covariant formalism developed in \cite{Loganayagam:2008is}, which was subsequently used in the construction of the bulk thermal effective action in \cite{Advant:2026Ztoa,Advant:2026zft}. Under a Weyl transformation of the metric, a general tensor $Q^{\mu\cdots}_{\quad\,\nu\cdots}$ of Weyl weight $w$ transforms as
\begin{equation}
\widetilde g_{\mu\nu}=e^{2\varphi}g_{\mu\nu}~,\qquad
{\widetilde Q}^{\mu\cdots}_{\quad\,\nu\cdots}=e^{-w\varphi}Q^{\mu\cdots}_{\quad\,\nu\cdots}~.
\end{equation}
In our conventions, the metric $g_{\mu\nu}$ has Weyl weight $-2$, while the thermal vector $v^\mu$ has Weyl weight zero. Therefore, the norm of the thermal vector has Weyl weight $-2$,
\begin{equation}
v^2=g_{\mu\nu}v^\mu v^\nu~,\qquad
\widetilde{v}^2=e^{2\varphi}v^2~.
\end{equation}
Using the norm of the thermal vector, let us define
\begin{equation}
\label{eq:sigmadef}
\sigma_v\equiv\frac12\ln v^2~,\qquad
\mathcal A_\mu\equiv\nabla_\mu\sigma_v~.
\end{equation}
Under a Weyl transformation, $\mathcal A_\mu$ transforms as a gauge connection,
\begin{equation}
\widetilde{\mathcal A}_\mu=\mathcal A_\mu+\nabla_\mu\varphi~.
\end{equation}
This allows us to define a Weyl-covariant derivative $D_\mu$ that preserves the Weyl weight of a tensor. For a general tensor of Weyl weight $w$, we have
\begin{equation}
\begin{split}
D_\alpha Q^{\mu\cdots}_{\quad\,\nu\cdots}&\equiv\nabla_\alpha Q^{\mu\cdots}_{\quad\,\nu\cdots}+w\mathcal A_\alpha Q^{\mu\cdots}_{\quad\,\nu\cdots}\\
&\qquad+\big[g_{\alpha\lambda}\mathcal A^\mu-\delta^\mu_{~\lambda}\mathcal A_\alpha-\delta^\mu_{~\alpha}\mathcal A_\lambda\big]Q^{\lambda\cdots}_{\quad\,\nu\cdots}+\cdots\\
&\qquad-\big[g_{\alpha\nu}\mathcal A^\lambda-\delta^\lambda_{~\alpha}\mathcal A_\nu-\delta^\lambda_{~\nu}\mathcal A_\alpha\big]Q^{\mu\cdots}_{\quad\,\lambda\cdots}-\cdots~.
\end{split}
\end{equation}
Here $\nabla_\alpha$ is the ordinary covariant derivative. The additional connection terms ensure that the derivative transforms covariantly under Weyl transformations.\footnote{With the choice of Weyl connection in \eqref{eq:sigmadef}, the thermal vector satisfies $D_\mu v^\mu=0$ and the conformal Killing equation becomes $D_{(\mu}v_{\nu)}=0$.} The commutator of two Weyl-covariant derivatives defines the Weyl-covariant curvature $\mathcal R^{~~~~\,\lambda}_{\alpha\beta\mu}$ with Weyl weight zero. In $d$ dimensions, the Weyl-covariant Schouten tensor and its trace are defined as
\begin{equation}
\label{eq:Wschouten}
\Swh_{\mu\nu}\equiv\frac{1}{d-2}\left(\mathcal R_{\mu\nu}-\frac{\mathcal R g_{\mu\nu}}{2(d-1)}\right)~,\qquad
\Swh=\Swh^\mu{}_\mu~.
\end{equation}
Although we have presented these expressions in general $d$ dimensions, we will restrict ourselves to $d=4$ in what follows.

Finally, we define the Weyl-covariant vorticity associated with the thermal vector as
\begin{equation}
\label{eq:Omegadef}
\Omega_{\mu\nu}\equiv D_\mu v_\nu-D_\nu v_\mu~.
\end{equation}
In the presence of a defect, we can also construct Weyl-covariant tensors associated with the intrinsic and extrinsic geometry of the defect. Let $n^{i\mu}$ denote the orthonormal normal vectors and $\mathcal A_a$ the pullback of the Weyl connection onto the defect worldvolume. Under a Weyl transformation, the extrinsic curvature and the intrinsic Ricci scalar of a two-dimensional defect transform as
\begin{equation}
\begin{split}
\widetilde K^i{}_{ab}
&=e^\varphi\left(K^i{}_{ab}
+\gamma_{ab}n^{i\mu}\nabla_\mu\varphi\right)~,\\
\widetilde R_{\mathcal W_\Sigma}
&=e^{-2\varphi}\left(R_{\mathcal W_\Sigma}
-2\nabla_{\mathcal W_\Sigma}^2\varphi\right)~.
\end{split}
\end{equation}
Using the transformation property of the Weyl connection defined in \eqref{eq:sigmadef}, we can construct the following Weyl-covariant quantities,
\begin{equation}
\label{eq:weylcovdefectgeometry}
\mathcal K^i{}_{ab}
\equiv K^i{}_{ab}-\gamma_{ab}n^{i\mu}\mathcal A_\mu~,\qquad
\mathcal R_{\mathcal W_\Sigma}
\equiv R_{\mathcal W_\Sigma}+2\nabla_a\mathcal A^a~,
\end{equation}
which transform homogeneously under Weyl transformations,
\begin{equation}
\widetilde{\mathcal K}^i{}_{ab}
=e^\varphi\mathcal K^i{}_{ab}~,\qquad
\widetilde{\mathcal R}_{\mathcal W_\Sigma}
=e^{-2\varphi}\mathcal R_{\mathcal W_\Sigma}~.
\end{equation}
The curvature of the normal connection $\mathcal F^\perp{}_{ab}{}^{ij}$ is already Weyl invariant.

For the rotating great-circle defect, using \eqref{eq:v2}, we obtain
\begin{equation}
\mathcal A_\mu\Big|_\Sigma
=\frac{1}{2f}\partial_\mu f\Big|_\Sigma=0~.
\end{equation}
Since $f$ is constant along the defect, its pullback also satisfies $\nabla_a\mathcal A^a=0$. Together with \eqref{eq:defectgeomzero}, this gives
\begin{equation}
\label{eq:weylcovdefectzero}
\mathcal K^i{}_{ab}=0~,\qquad
\mathcal R_{\mathcal W_\Sigma}=0~,\qquad
\mathcal F^\perp{}_{ab}{}^{ij}=0~.
\end{equation}
Thus, the Weyl-covariant curvature tensors associated with the defect embedding and their tangential covariant derivatives do not contribute to $\mathcal I_\Sigma$. The presence of the defect, however, allows additional contractions of the ambient Weyl-covariant tensors that distinguish the directions tangent and transverse to the defect. For this purpose, we introduce a set of projectors in the following subsection.
\subsection{Defect projectors}\label{ww2}

It is useful to introduce a set of projectors that distinguish the thermal direction, the spatial direction along the defect and the directions transverse to it. Let $\Pi^\mu{}_\nu$ be the projector onto the tangent space of the defect worldvolume $\mathcal W_\Sigma$ and
\begin{equation}
N^\mu{}_\nu
=
\delta^\mu{}_\nu-\Pi^\mu{}_\nu
\end{equation}
the normal projector. Since the thermal vector is tangent to the great-circle defect, it selects one preferred direction within the two-dimensional defect worldvolume. We define
\begin{equation}
Q^\mu{}_\nu
=
\frac{v^\mu v_\nu}{v^2}
\end{equation}
and the complementary spatial tangent projector
\begin{equation}
P^\mu{}_\nu
=
\Pi^\mu{}_\nu-Q^\mu{}_\nu~.
\end{equation}
Thus $Q$ selects the thermal direction, $P$ the remaining spatial direction along the defect, and $N$ the two normal directions. Note that the above quantities have Weyl weight zero.

Let us now present the explicit form of the projectors for rotating $S^3$ with defect $\Sigma$. In $\left(\partial_\tau,\partial_\phi,\partial_{y_1},\partial_{y_2}\right)$ coordinate basis, the projectors $Q,\,P,\,\Pi$ and $N$ on the defect are given in the following matrix form
\begin{equation}
\begin{split}
&Q^\mu{}_\nu
	=
	\frac{1}{1-\omega_{\parallel}^{2}}
	\begin{pmatrix}
		1 & -i\omega_{\parallel} & 0 & 0 \\
		-i\omega_{\parallel} & -\omega_{\parallel}^{2} & 0 & 0 \\
		0 & 0 & 0 & 0 \\
		0 & 0 & 0 & 0
	\end{pmatrix}~,\qquad  P^\mu{}_\nu
	=
	\frac{1}{1-\omega_{\parallel}^{2}}
	\begin{pmatrix}
		-\omega_{\parallel}^{2} & i\omega_{\parallel} & 0 & 0 \\
		i\omega_{\parallel} & 1 & 0 & 0 \\
		0 & 0 & 0 & 0 \\
		0 & 0 & 0 & 0
	\end{pmatrix}~,\\& \Pi^\mu{}_\nu
	=
	Q^\mu{}_\nu+P^\mu{}_\nu
	=
	\begin{pmatrix}
		1 & 0 & 0 & 0 \\
		0 & 1 & 0 & 0 \\
		0 & 0 & 0 & 0 \\
		0 & 0 & 0 & 0
	\end{pmatrix}~,\qquad N^\mu{}_\nu
	=
	\delta^\mu{}_\nu-\Pi^\mu{}_\nu
	=
	\begin{pmatrix}
		0 & 0 & 0 & 0 \\
		0 & 0 & 0 & 0 \\
		0 & 0 & 1 & 0 \\
		0 & 0 & 0 & 1
	\end{pmatrix}~.
\end{split}
\end{equation}
From the explicit expressions of the projectors, we see that the components of $Q^\mu{}_\nu$ are constant along the defect, i.e. $\partial_a Q^\mu{}_\nu=0$. Moreover, in the adapted coordinates, $\partial_\lambda g_{\mu\nu}\big|_\Sigma=0$, and hence the Christoffel symbols vanish on the defect. It follows that
\begin{equation}
\nabla_a Q^\mu{}_\nu
=\partial_a Q^\mu{}_\nu
+\Gamma^\mu{}_{a\rho}Q^\rho{}_\nu
-\Gamma^\rho{}_{a\nu}Q^\mu{}_\rho=0~.
\end{equation}
Since the Weyl connection also vanishes on the defect, $\mathcal A_\mu\big|_\Sigma=0$, we have
\begin{equation}
D_a Q^\mu{}_\nu=\nabla_a Q^\mu{}_\nu=0~.
\end{equation}
Following the same argument for the other projectors, we obtain
\begin{equation}
\label{eq:projderzero}
D_aQ^\mu{}_\nu=0~,\qquad
D_aP^\mu{}_\nu=0~,\qquad
D_aN^\mu{}_\nu=0~.
\end{equation}
Thus, tangential Weyl-covariant derivatives of the projectors do not introduce any additional local geometric data on the defect.


\subsection{Manifestly Weyl-invariant local action}

Since the ambient geometry is conformally flat and admits a conformal Killing vector $v^\mu$, the ambient Weyl-covariant tensors and their derivatives at arbitrary derivative order can be expressed in terms of a finite set of tensorial data, as shown in~\cite{Advant:2026Ztoa,Advant:2026zft}. In particular, in four dimensions, the local Weyl-invariant scalar entering the bulk thermal effective action can be constructed from the following scalar quantities,
\begin{equation}
v^2\Swh~,\qquad
\tr\!\big(\Omega^2\big)~,\qquad
v^2\mathcal B^2~,\qquad
v^2\mathcal B_\mu\big(\Omega^2\big)^{\mu\nu}\mathcal B_\nu~,
\end{equation}
where $\mathcal B_\mu\equiv\Swh_{\mu\nu}v^\nu$. 

In the presence of the defect, we have three additional projectors $Q^\mu{}_\nu$, $P^\mu{}_\nu$ and $N^\mu{}_\nu$, which allow further contractions of the ambient Weyl-covariant tensors. However, as shown in \eqref{eq:projderzero}, their tangential Weyl-covariant derivatives vanish on the defect. Moreover, the Weyl-covariant tensors associated with the intrinsic and extrinsic geometry of the defect vanish according to \eqref{eq:weylcovdefectzero}. Thus, it is sufficient to consider algebraic contractions of the finite set of ambient tensorial data with the defect projectors. Evaluating these contractions on the rotating great-circle background, we find that all local Weyl-invariant scalars in the parity-even sector, at arbitrary derivative order, can be constructed from the following three independent quantities,
\begin{align}
\label{eq:three-local-invariants}
\mathcal X
&\equiv 2v^2P^{\mu\nu}\Swh_{\mu\nu}~,
\\
\mathcal Y
&\equiv \frac18\tr_\perp\!\big(\Omega^2\big)~,
\\
\mathcal H
&\equiv -v^2P^{\mu\nu}
\bigl(\Swh_{\mu\rho}v^\rho\bigr)
\bigl(\Swh_{\nu\sigma}v^\sigma\bigr)~,
\end{align}
where
\begin{equation}
\tr_\perp\!\big(\Omega^2\big)
\equiv N^\mu{}_\nu\Omega^\nu{}_\rho N^\rho{}_\sigma\Omega^\sigma{}_\mu~.
\end{equation}
The first two quantities appear at two derivatives, while $\mathcal H$ appears at four derivatives. The details of their construction, together with the proof that no additional independent scalar structures arise at higher derivative orders, are presented in appendix~\ref{app:finite}.

Having established the finite set of independent Weyl-invariant quantities, we can express the local scalar appearing in \eqref{zrotloc} as
\begin{equation}
\label{eq:IasF}
\mathcal I_\Sigma=F(\mathcal X,\mathcal Y,\mathcal H)~,
\end{equation}
where $F$ admits the following formal power-series expansion,
\begin{equation}
\label{eq:Fexpansion}
F(\mathcal X,\mathcal Y,\mathcal H)
=\sum_{a,b,c\geq0}C_{abc}\,\mathcal X^a\mathcal Y^b\mathcal H^c~.
\end{equation}
The coefficients $C_{abc}$ contain the microscopic information of the defect CFT, but are independent of the thermal and angular compactification data. Therefore, the local Weyl-invariant contribution to the defect partition function takes the form
\begin{equation}
\ln Z_{\rm def}^{\rm rot,loc}
=\int_{\mathcal W_\Sigma}d^2\sigma\,
\frac{\sqrt{\gamma}}{v^2}
F(\mathcal X,\mathcal Y,\mathcal H)~.
\end{equation}
Thus, the angular dependence of the local defect partition function at arbitrary derivative order is determined by these three Weyl-invariant geometric quantities.

\section{Explicit local structures and the analytic local partition function}
\label{sec:loworders}

\subsection{Evaluation of the three local invariants}\label{subsec:loc_inv}
The three Weyl-invariant quantities introduced in \eqref{eq:three-local-invariants} can be evaluated explicitly on the rotating great-circle background. The detailed computation is performed in appendix~\ref{app:finite}, and the results are
\begin{equation}
\label{eq:XYZeval}
\mathcal X=\beta^2\big(1+\ompa^2\big)~,\qquad
\mathcal Y=\beta^2\ompe^2~,\qquad
\mathcal H=\beta^4\ompa^2~.
\end{equation}
It is useful to separate the powers of $\beta$ and define quantities
\begin{equation}
\label{eq:UVHdef}
U=1+\ompa^2~,
\qquad
V=\ompe^2~,
\qquad
\Hang=\ompa^2~,
\end{equation}
so that the Weyl invariant scalars $\mathcal X,\mathcal Y$ and $\mathcal H$ can be rewritten as
\begin{equation}
\label{eq:invariantsUVH}
\mathcal X=\beta^2U~,
\qquad
\mathcal Y=\beta^2V~,
\qquad
\mathcal H=\beta^4\Hang~.
\end{equation}
Although $\Hang=U-1$ as an ordinary function of the angular velocity, the two quantities have different derivative grading: $U$ first appears at two derivatives, whereas $\Hang$ first appears at four derivatives. They must therefore be kept as distinct generators of the derivative expansion.

The defect measure is equally simple. Using \eqref{eq:v2defect}, we find
\begin{align}
\label{eq:defectmeasure}
\int_{\mathcal W_\Sigma}
d^2\sigma\,
\frac{\sqrt{\gamma}}{v^2}
&=
\int_0^\beta d\tau
\int_0^{2\pi}d\phi\,
\frac{1}{\beta^2\big(1-\ompa^2\big)}
=
\frac{2\pi}{\beta\big(1-\ompa^2\big)}~.
\end{align}
We will absorb the overall factor $2\pi$ into the coefficients $C_{abc}$.

\subsection{Analytic form of the local defect partition function}
In this subsection, we will explore the analytic structure of $\ln  Z_{\rm def}^{\rm rot,loc}$ from \eqref{zrotloc} in detail. Having evaluated all the independent local Weyl-invariant scalars, we substitute \eqref{eq:invariantsUVH} into \eqref{eq:IasF},  and obtain the complete local Weyl-invariant defect partition function
\begin{equation}
\label{eq:analyticlocal}
\ln  Z_{\rm def}^{\rm rot,loc}
=
\frac{1}{\beta\big(1-\ompa^2\big)}
F\Big(
\beta^2\big(1+\ompa^2\big),
\beta^2\ompe^2,
\beta^4\ompa^2
\Big)~.
\end{equation}
Using the power-series expansion \eqref{eq:Fexpansion}, this becomes
\begin{equation}
\label{eq:analyticlocalsum}
\ln  Z_{\rm def}^{\rm rot,loc}
=
\frac{1}{\beta\big(1-\ompa^2\big)}
\sum_{a,b,c\geq0}
C_{abc}\,
\beta^{2a+2b+4c}
U^aV^b\Hang^c~.
\end{equation}
Thus the angular dependence at every order is fixed by the three local geometric data $U,V,\Hang$; only the coefficients $C_{abc}$ depend on the microscopic defect theory.

At the first few derivative orders, \eqref{eq:analyticlocalsum} gives
\begin{equation}
\label{eq:fullq2action}
\begin{aligned}
\beta\big(1-\ompa^2\big)\ln  Z_{\rm def}^{\rm rot,loc}
={}&
C_0
+\beta^2\!\left(C_UU+C_VV\right)
\\
&+
\beta^4
\!\left(
C_{UU}U^2
+C_{UV}UV
+C_{VV}V^2
+C_H\Hang
\right)
+\cO\!\left(\beta^6\right)~.
\end{aligned}
\end{equation}
In particular, at two derivatives there are only the two structures $U$ and $V$, while at four derivatives the independent structures are
\begin{equation}\label{UVHbasis}
U^2~,\qquad UV~,\qquad V^2~,\qquad \Hang~.
\end{equation}
A completely general quadratic polynomial in $\ompa^2$ and $\ompe^2$ would contain six coefficients. The reduction to four is therefore already a low-order manifestation of the local finite-data constraint.

From \eqref{eq:invariantsUVH}, we see that there are two independent Weyl-invariant generators at two derivatives and one additional generator at four derivatives. Since the independent structures at higher derivative orders are obtained from their products, the generating function for the number of independent structures at order $2q$ is given by
\begin{equation}
\label{eq:Hilbert}
\sum_{q=0}^{\infty}N_{\rm EFT}(q)x^q
=\frac{1}{(1-x)^2(1-x^2)}~,\qquad
N_{\rm EFT}(q)=\left\lfloor\frac{(q+2)^2}{4}\right\rfloor~.
\end{equation}
Grouping together all monomials of the same derivative order, \eqref{eq:analyticlocalsum} can equivalently be written as
\begin{equation}
\label{eq:localgeneral}
\ln  Z_{\rm def}^{\rm rot,loc}
=
\frac{1}{\beta\big(1-\ompa^2\big)}
\sum_{q=0}^{\infty}
\beta^{2q}
P_q\big(\ompa^2,\ompe^2\big)~,
\end{equation}
where $P_q$ is an arbitrary linear combination of the monomials \eqref{UVHbasis} satisfying $a+b+2c=q$. The explicit form of $P_q$ is given by
\begin{equation}\label{eq:pqequation}
P_q\big(\ompa^2,\ompe^2\big)=\sum_{\substack{a,b,c\geq0\\a+b+2c=q}}
C_{abc}\,
U^aV^b\Hang^c~.   
\end{equation}
This equation follows directly from the finite set of local Weyl-invariant data in \eqref{eq:three-local-invariants}.
\section{Chiral thermal variables and rotation--temperature reciprocity}
\label{sec:z2structure}

Let us start with the local Weyl-invariant defect partition function obtained in \eqref{eq:analyticlocal},
\begin{equation}
\ln Z_{\rm def}^{\rm rot,loc}
=
\frac{1}{\beta\big(1-\ompa^2\big)}
F(\mathcal X,\mathcal Y,\mathcal H)~.
\end{equation}
It is useful to express this partition function in terms of the conformal generators along the defect. The conformal symmetry preserved by a planar surface defect contains $SL(2,\mathbb R)_L\times SL(2,\mathbb R)_R$, whose Cartan generators are related to the dilatation and the angular momentum along the defect as
\begin{equation}
D=L_0+\bar L_0~,\qquad J_\parallel=L_0-\bar L_0~.
\end{equation}
The combination of generators appearing in the thermal trace \eqref{eq:ZD} can therefore be written as
\begin{equation}
\label{eq:chiraltrace}
\beta\!\left(D-\ompa J_\parallel-\ompe J_\perp\right)
=\beta_L L_0+\beta_R\bar L_0-\beta_\perp J_\perp~,
\end{equation}
where we have defined
\begin{equation}
\label{eq:chiralbetas}
\beta_L\equiv\beta\big(1-\ompa\big)~,\qquad
\beta_R\equiv\beta\big(1+\ompa\big)~,\qquad
\beta_\perp\equiv\beta\ompe~.
\end{equation}
Note that this is simply a reparameterization of the thermal and angular variables.

In terms of these variables, the three Weyl-invariant quantities in \eqref{eq:XYZeval} take the following form
\begin{equation}
\label{eq:chiralinvariants}
\mathcal X=\frac{\beta_L^2+\beta_R^2}{2}~,\qquad
\mathcal Y=\beta_\perp^2~,\qquad
\mathcal H=\frac{\left(\beta_R^2-\beta_L^2\right)^2}{16}~.
\end{equation}
It is also useful to note the following relations,
\begin{equation}
\label{eq:chiralproduct}
\beta_L^2\beta_R^2=\mathcal X^2-4\mathcal H~,\qquad
\beta^2\big(1-\ompa^2\big)=\beta_L\beta_R~.
\end{equation}
Thus, $\mathcal X$ and $\mathcal H$ generate the symmetric polynomials in $\beta_L^2$ and $\beta_R^2$, while $\mathcal Y$ accounts for the transverse rotation. Equivalently,
\begin{equation}
\label{eq:chiralring}
\mathbb R[\mathcal X,\mathcal Y,\mathcal H]
=\mathbb R_{S_2}[\beta_L^2,\beta_R^2]\otimes\mathbb R[\beta_\perp^2]~.
\end{equation}
Using \eqref{eq:chiralproduct}, the local defect partition function \eqref{eq:analyticlocal} can now be expressed as
\begin{equation}
\label{eq:chiralpartition}
\frac{\ln Z_{\rm def}^{\rm rot,loc}}{\beta}
=\frac{F(\mathcal X,\mathcal Y,\mathcal H)}{\beta_L\beta_R}~.
\end{equation}
Let us now consider the following $\mathbb Z_2$ operation,
\begin{equation}
\label{eq:Rlambda}
\Rop:\quad
(\beta_L,\beta_R,\beta_\perp)
\longrightarrow
(-\beta_L,\beta_R,\beta_\perp)~,\qquad
\Rop^2=1~.
\end{equation}
It is evident from \eqref{eq:chiralinvariants} that all three Weyl-invariant quantities remain unchanged under this operation, whereas the denominator in \eqref{eq:chiralpartition} changes sign. Therefore, the local Weyl-invariant defect partition function satisfies
\begin{equation}
\label{eq:centralrot}
(1+\Rop)\circ\left[\frac{\ln Z_{\rm def}^{\rm rot,loc}}{\beta}\right]=0~.
\end{equation}
The relation \eqref{eq:centralrot} is a consequence of locality and Weyl invariance of the defect thermal effective action.

In terms of the original thermal and angular variables, the operation \eqref{eq:Rlambda} takes the form
\begin{equation}
\label{eq:Rlambda_original}
\Rop:\quad
\left(\beta;\omega_\parallel,\omega_\perp\right)
\longrightarrow
\left(\beta\omega_\parallel;\omega_\parallel^{-1},\frac{\omega_\perp}{\omega_\parallel}\right)~.
\end{equation}
The relation \eqref{eq:centralrot} holds at every order in the derivative expansion. In particular, at derivative order $2q$, the invariance of $\beta^{2q}P_q\big(\ompa^2,\ompe^2\big)$ under \eqref{eq:Rlambda_original} implies
\begin{equation}
\label{eq:allorderreciprocity}
P_q\big(\ompa^2,\ompe^2\big)
=\ompa^{2q}P_q\!\left(\ompa^{-2},\frac{\ompe^2}{\ompa^2}\right)~,
\end{equation}
which can also be verified directly from the expression for $P_q\big(\ompa^2,\ompe^2\big)$ in \eqref{eq:pqequation}. Thus, the $\mathbb Z_2$ operation relates the angular dependence of the defect partition function at every order in the local high-temperature expansion.

\section{Defect Weyl anomaly and cylinder energy}
\label{sec:anomaly}

\subsection{Round-to-optical Weyl transformation}
\label{sec:roundrot}

Let us first determine the relation between $Z_{\rm def}^{\rm round}$ and $Z_{\rm def}^{\rm rot}$ introduced in section~\ref{sec:geometry}. The Weyl transformation from the round metric to the optical metric is given by
\begin{equation}
e^{2\varphi}=\frac{\beta^2}{v^2}=\frac{1}{f}~,\qquad
f\Big|_\Sigma=1-\ompa^2~.
\end{equation}
Since the great-circle defect is intrinsically flat and totally geodesic, and the ambient space is conformally flat, we have
\begin{equation}
\label{eq:flat_cond}
R_{\mathcal W_\Sigma}=0~,\qquad
\mathring K^2=\mathring K_{~ab}^{i}\mathring K^{~ab}_i=0~,\qquad
W_\parallel=0~
\end{equation}
in both Weyl frames. Furthermore, the Weyl factor is constant along the defect, and hence the defect  Wess-Zumino functional\footnote{It is defined as
\begin{equation}
S_{\rm WZ}[\gamma;\varphi]
=-
\frac{1}{24\pi}
\int_{\mathcal W_\Sigma}d^2\sigma\sqrt{\gamma}
\left[
b\left(\varphi R_{\mathcal W_\Sigma}
+\gamma^{ab}\nabla_a\varphi\nabla_b\varphi\right)
+d_1\varphi\mathring K^2-d_2\varphi W_\parallel
\right]-\frac{b}{12\pi}\int_{\partial\mathcal W_\Sigma}ds\,\varphi k_g~.
\end{equation}
Here $k_g=t^at^b\nabla_a n_b$ is the geodesic curvature of the boundary $\partial\mathcal W_\Sigma$. Also $t^a$ is a unit vector tangent to the boundary and $n^a$ is an outward pointing unit vector orthogonal to $t^a$. The defect Wess-Zumino functional satisfy the following condition
\begin{equation}
\begin{split}
&\ln Z_{\rm def}[e^{2\varphi}\gamma]=\ln Z_{\rm def}[\gamma]+S_{\rm WZ}[\gamma;\varphi]~.
\end{split}
\end{equation}} vanishes. Since the ambient Weyl anomaly cancels in the bulk subtraction, in our choice of renormalization scheme we obtain
\begin{equation}
\label{eq:roundrotzero}
\ln Z_{\rm def}^{\rm round}=\ln Z_{\rm def}^{\rm rot}~.
\end{equation}

\subsection{Defect Casimir energy}

Although the round-to-optical Weyl transformation does not generate an anomalous contribution, the conformal transformation from flat space to the cylinder relates the defect vacuum energy to the defect Weyl anomaly. The corresponding conformal transformation is given by
\begin{equation}
\label{eq:radialmap}
ds_{\rm flat}^2=dr^2+r^2d\Omega_3^2
=e^{2\tau}\left(d\tau^2+d\Omega_3^2\right)
=e^{2\tau}ds_{\rm cyl}^2~,\quad\mathrm{where}\quad r=e^\tau~.
\end{equation}
It was shown in \cite{Zhou:2026rph} that, in the renormalization scheme in which the trivial defect Weyl anomalies vanish, the vacuum energy\footnote{In our conventions, it is defined as
\begin{equation}
E^{\rm can}_{\rm def}=-\int_{0}^{2\pi} d\phi\, T^{\rm cyl}_{\tau\tau}    
\end{equation}
where the Euclidean stress tensor on the defect worldvolume $\mathcal{W}_{\rm\Sigma}$ is given by $T_{ab}=-\frac{2}{\sqrt{\gamma}}\frac{\delta \ln Z_{\rm def}[\gamma]}{\delta\gamma^{ab}}$.} associated with the great-circle defect is given by
\begin{equation}
\label{eq:Ecanonical}
E_{\rm def}^{\rm can}=-\frac{b}{12}~.
\end{equation}
In particular, the vacuum energy in this scheme is independent of the other two defect anomaly coefficients $d_1$ and $d_2$. Combining \eqref{eq:trace-round}, \eqref{eq:roundrotzero} and \eqref{eq:Ecanonical}, we obtain
\begin{equation}
\label{zdefD}
\ln Z_{\rm def}^{D}
=\ln Z_{\rm def}^{\rm rot}-\frac{b}{12}\beta~.
\end{equation}
Thus, although the defect Weyl anomaly vanishes locally on the rotating cylinder, the defect Euler anomaly coefficient enters the partition function through the difference between the cylinder Hamiltonian and the dilatation generator.

\section{The anomaly equation and the $Z$ to $b$ projection}
\label{sec:main}

We will now combine \eqref{zdefD} with the $\mathbb Z_2$ relation \eqref{eq:centralrot} to extract the defect Weyl anomaly coefficient $b$ from the rotating partition function.

\subsection{The anomaly equation}
In this subsection, all relations are understood within the local high-temperature expansion.
Multiplying \eqref{zdefD} by $\beta\big(1-\ompa^2\big)$ and using the analytic form of the local defect partition function in \eqref{eq:analyticlocal}, together with \eqref{eq:chiralproduct}, we obtain
\begin{equation}
\label{eq:chiralEuler}
\beta\big(1-\ompa^2\big)\ln Z_{\rm def}^{D}
=F(\mathcal X,\mathcal Y,\mathcal H)-\frac{b}{12}\beta_L\beta_R~.
\end{equation}
The two terms on the right-hand side of \eqref{eq:chiralEuler} have different transformation properties under the $\mathbb Z_2$ operation $\Rop$ defined in \eqref{eq:Rlambda}. While the Weyl-invariant function $F(\mathcal X,\mathcal Y,\mathcal H)$ remains unchanged, the product $\beta_L\beta_R$ changes sign. Therefore,
\begin{equation}
\Rop\circ\left[\beta\big(1-\ompa^2\big)\ln Z_{\rm def}^{D}\right]
=F(\mathcal X,\mathcal Y,\mathcal H)+\frac{b}{12}\beta_L\beta_R~.
\end{equation}
Subtracting this equation from \eqref{eq:chiralEuler}, we obtain
\begin{equation}
\label{eq:chiraloddprojection}
(1-\Rop)\circ\left[\beta\big(1-\ompa^2\big)\ln Z_{\rm def}^{D}\right]
=-\frac{b}{6}\beta_L\beta_R~.
\end{equation}
Thus, the Weyl-invariant contribution is even under $\Rop$, whereas the anomaly contribution is odd in the combination appearing in \eqref{eq:chiralEuler}.

Using \eqref{eq:chiralproduct}, we can equivalently rewrite \eqref{eq:chiralEuler} as
\begin{equation}
\frac{\ln Z_{\rm def}^{D}}{\beta}
=\frac{F(\mathcal X,\mathcal Y,\mathcal H)}{\beta_L\beta_R}-\frac{b}{12}~.
\end{equation}
In this form, the transformation properties of the two contributions are reversed. The Weyl-invariant contribution is odd under $\Rop$, while the anomaly contribution remains unchanged. Consequently, applying the operation $(1+\Rop)$, we obtain
\begin{equation}
\label{eq:centralD}
(1+\Rop)\circ\left[\frac{\ln Z_{\rm def}^{D}}{\beta}\right]
=-\frac{b}{6}~.
\end{equation}
This is the main result of our paper. The operation $(1+\Rop)$ eliminates the Weyl-invariant contribution at every order in the local derivative expansion, independently of the microscopic coefficients $C_{abc}$, leaving only the defect Euler anomaly coefficient $b$.

\subsection{Extraction at imaginary angular velocity}

The relation \eqref{eq:centralD} provides a prescription for extracting the defect Euler anomaly coefficient $b$ at arbitrary angular velocities. An alternative prescription is to evaluate the partition function at the special angular point $\ompa=i$ and $\ompe=0$. At this point, the $\mathbb Z_2$ operation \eqref{eq:Rlambda_original} leaves the squared angular velocities unchanged while taking $\beta^2\rightarrow-\beta^2$. Consequently, the reciprocity relation \eqref{eq:allorderreciprocity} becomes
\begin{equation}
\label{eq:oddqvanish}
P_q(-1,0)=(-1)^qP_q(-1,0)~.
\end{equation}
Thus, $P_q(-1,0)$ vanishes for odd $q$, implying that the Weyl-invariant contributions at orders $\beta,\beta^5,\beta^9,\ldots$ vanish. Using \eqref{eq:fullq2action} and \eqref{zdefD}, the first few terms in the local high-temperature expansion are given by
\begin{equation}
\label{eq:projected}
\ln Z_{\rm def}^{D}(\beta;i,0)
=\frac{C_0}{2\beta}-\frac{b}{12}\beta-\frac{C_H}{2}\beta^3+\mathcal O\big(\beta^7\big)~.
\end{equation}
Therefore, the defect Euler anomaly coefficient can be extracted directly from the coefficient of the term linear in $\beta$,
\begin{equation}
\label{eq:mainresult}
b=-12\,\ln Z_{\rm def}^{D}(\beta;i,0)\Big|_{\beta^1}~.
\end{equation}
Alternatively, the defect Euler anomaly coefficient can also be extracted from the partition function in the neighbourhood of zero angular velocity. Using \eqref{eq:fullq2action} and \eqref{zdefD}, we obtain
\begin{equation}
\ln Z_{\rm def}^{D}\big(\beta;\ompa,\ompe\big)\Big|_{\beta^1}
=-\frac{b}{12}+\frac{C_U\big(1+\ompa^2\big)+C_V\ompe^2}{1-\ompa^2}~.
\end{equation}
Consequently, the coefficient $C_U$ can be eliminated by taking the following combination,
\begin{equation}
\label{eq:derivativeb}
b=-12\left[\left(1-\frac14\frac{\partial^2}{\partial\omega_\parallel^2}\right)\ln Z_{\rm def}^{D}(\beta;\ompa,\ompe)\right]_{\ompa=\ompe=0}\Bigg|_{\beta^1}~.
\end{equation}
\subsection{Algebraic constraints on the expansion coefficients}

Let us introduce the variables $x_\parallel\equiv 1-\omega_\parallel^2$
and $x_\perp\equiv 1-\omega_\perp^2$, in terms of which the quantities
defined in \eqref{eq:UVHdef} take the form
\begin{equation}
\label{eq:UVHdefxparalleperp}
U=2-x_\parallel~,\qquad
V=1-x_\perp~,\qquad
\Hang=1-x_\parallel~.
\end{equation}
Substituting these expressions into \eqref{eq:localgeneral}
and \eqref{eq:pqequation}, and including the anomaly contribution
in \eqref{zdefD}, we obtain the following expansion in small
$\beta^2$, $x_\parallel$ and $x_\perp$,
\begin{equation}
\label{eq:defhtomeg}
\ln Z_{\rm def}^{D}
=-\frac{1}{\beta x_\parallel}
\left[
\sum_{m,n,p=0}^{\infty}
a^{\rm def}_{m,n,p}x_\parallel^m x_\perp^n
\left(\beta^2\right)^{m+n+p}
\right]~.
\end{equation}
The coefficients $a^{\rm def}_{m,n,p}$ are theory-dependent
constants. Unlike the corresponding bulk expansion, there is
no symmetry under the exchange of $m,n$ and $p$, since the defect
distinguishes the two rotation planes.

Following \cite{Advant:2026Ztoa}, we can organize the expansion
\eqref{eq:defhtomeg} in the below semi-universal form,
\begin{equation}
\label{eq:defsemiuniversal}
\ln Z_{\rm def}^{D}
=-\frac{1}{\beta x_\parallel}
\sum_{m,n=0}^{\infty}
h^{\rm def}_{m,n}(\beta)x_\parallel^m x_\perp^n~,
\end{equation}
where the coefficient functions $h^{\rm def}_{m,n}(\beta)$
admit the formal high-temperature expansion
\begin{equation}
\label{eq:hfunctions}
h^{\rm def}_{m,n}(\beta)
\equiv\sum_{p=0}^{\infty}
a^{\rm def}_{m,n,p}\left(\beta^2\right)^{m+n+p}~.
\end{equation}
In terms of the variables $(\beta^2,x_\parallel,x_\perp)$,
the $\mathbb Z_2$ operation \eqref{eq:Rlambda_original} acts as
\begin{equation}
\label{eq:z2action}
\mathfrak R:\quad
\left(\beta^2,x_\parallel,x_\perp\right)
\longrightarrow
\left(
\beta^2(1-x_\parallel),
-\frac{x_\parallel}{1-x_\parallel},
\frac{x_\perp-x_\parallel}{1-x_\parallel}
\right)~.
\end{equation}
Substituting \eqref{eq:defsemiuniversal} into
\eqref{eq:chiraloddprojection} and comparing the coefficients
of different powers of $x_\parallel$ and $x_\perp$, we obtain
an infinite family of constraints on the functions
$h^{\rm def}_{m,n}(\beta)$. Among these, the only inhomogeneous
constraint arises from the coefficient of $x_\parallel$ and
involves the three functions $h^{\rm def}_{0,0}(\beta)$,
$h^{\rm def}_{1,0}(\beta)$ and $h^{\rm def}_{0,1}(\beta)$,
\begin{equation}
\label{eq:firstconstraint}
\beta\frac{d}{d\beta}h^{\rm def}_{0,0}(\beta)
+4h^{\rm def}_{1,0}(\beta)
+2h^{\rm def}_{0,1}(\beta)
=\frac{b}{3}\beta^2~.
\end{equation}
Substituting the power-series expansion \eqref{eq:hfunctions}
into the above differential constraint and comparing the
coefficients of $\beta^{2q}$, we obtain the algebraic relations
\begin{equation}
\label{eq:algebratcconstraint}
\begin{aligned}
a^{\rm def}_{0,0,1}
+2a^{\rm def}_{1,0,0}
+a^{\rm def}_{0,1,0}
&=\frac{b}{6}~, && q=1~,\\[2mm] qa^{\rm def}_{0,0,q}
+2a^{\rm def}_{1,0,q-1}
+a^{\rm def}_{0,1,q-1}
&=0~, && q\geq 2~.
\end{aligned}
\end{equation}
The first relation provides an alternative prescription
for extracting the defect Euler anomaly coefficient $b$,
analogous to the algebraic relation for the bulk Euler
anomaly coefficient $a$ obtained in \cite{Advant:2026Ztoa}.

\section{Free-field and holographic checks}
\label{sec:checks}

\subsection{Free scalar monodromy defect}
\label{sec:monodromy}

Let us now test our proposal for extracting the defect Euler anomaly coefficient $b$ by considering a free complex conformal scalar in the presence of a codimension-two monodromy defect. The monodromy defect is introduced by imposing the following condition on the scalar field $\Phi$ around the defect \cite{Bianchi:2021Monodromy},
\begin{equation}
\Phi(\psi+2\pi)=e^{2\pi i\alpha}\Phi(\psi)~,\qquad 0<\alpha<1~.
\end{equation}
The effect of the monodromy is to shift the angular momentum in the transverse direction from $m$ to $m+\alpha$. Consequently, for the regular choice of boundary condition at the defect, the single-particle spectrum on $S^3$ is given by
\begin{equation}
\varepsilon_{n\ell m}=1+|\ell|+|m+\alpha|+2n~,\qquad n\geq0~,\qquad \ell,m\in\mathbb Z~,
\end{equation}
where $\ell$ and $m+\alpha$ are the angular momenta along and transverse to the defect, respectively, and $n$ labels the radial excitations.

Let us define the single-particle partition function with an auxiliary inverse-temperature variable $u$, which will subsequently be replaced by $j\beta$ in the multiparticle partition function. Summing over the radial excitations and the angular momentum along the defect, we obtain
\begin{equation}
\begin{split}
z_\alpha(u;\ompa,\ompe)
&=\sum_{n=0}^{\infty}\sum_{\ell,m\in\mathbb Z}
e^{-u\left(\varepsilon_{n\ell m}-\ompa\ell-\ompe(m+\alpha)\right)}\\
&=\frac{e^{-u}N_\alpha(u;\ompe)}{1-e^{-2u}}
\sum_{\ell\in\mathbb Z}e^{-u\left(|\ell|-\ompa\ell\right)}\\
&=\frac{e^{-u}N_\alpha(u;\ompe)}
{\left(1-e^{-(1-\ompa)u}\right)
\left(1-e^{-(1+\ompa)u}\right)}~,
\end{split}
\end{equation}
where the sum over the transverse angular momentum is given by
\begin{equation}
\label{eq:monNfull}
\begin{split}
N_\alpha(u;\ompe)
&=\sum_{m\in\mathbb Z}e^{-u\left(|m+\alpha|-\ompe(m+\alpha)\right)}\\
&=\frac{e^{-\alpha(1-\ompe)u}}{1-e^{-(1-\ompe)u}}
+\frac{e^{-(1-\alpha)(1+\ompe)u}}{1-e^{-(1+\ompe)u}}~.
\end{split}
\end{equation}
Subtracting the single-particle partition function in the absence of the defect, we obtain
\begin{equation}
\label{eq:monz}
\Delta z_\alpha(u;\ompa,\ompe)
=z_\alpha(u;\ompa,\ompe)-z_0(u;\ompa,\ompe)
=\frac{N_\alpha(u;\ompe)-N_0(u;\ompe)}
{2\!\left[\cosh u-\cosh(\ompa u)\right]}~.
\end{equation}
Since the complex conjugate field carries the opposite monodromy, its contribution is obtained by taking $\ompe\rightarrow-\ompe$. It is therefore useful to define
\begin{equation}
\begin{split}
N_{\alpha,+}(u;\ompe)
&\equiv\frac12\!\left[N_\alpha(u;\ompe)+N_\alpha(u;-\ompe)\right]~,\\
\Delta z_{\alpha,+}(u;\ompa,\ompe)
&\equiv\frac12\!\left[\Delta z_\alpha(u;\ompa,\ompe)
+\Delta z_\alpha(u;\ompa,-\ompe)\right]~.
\end{split}
\end{equation}
To obtain the high-temperature expansion, we expand the numerator of \eqref{eq:monz} around $u=0$,
\begin{equation}
N_{\alpha,+}(u;\ompe)-N_{0,+}(u;\ompe)
=-\eta u+\frac{\eta^2\big(1+3\ompe^2\big)}{12}u^3+\cO(u^5)~,
\qquad \eta\equiv\alpha(1-\alpha)~.
\end{equation}
Substituting this into \eqref{eq:monz} and expanding the denominator, we obtain
\begin{equation}
\label{eq:monsmall}
\Delta z_{\alpha,+}(u;\ompa,\ompe)
=-\frac{\eta}{\big(1-\ompa^2\big)u}
+\frac{\eta^2(1+3\ompe^2)+\eta\big(1+\ompa^2\big)}
{12\big(1-\ompa^2\big)}u+\cO\big(u^3\big)~.
\end{equation}
The multiparticle partition function for the complex scalar is obtained from the bosonic plethystic sum,
\begin{equation}
\label{eq:monpleth}
\ln Z_{\rm def}^{D}(\beta;\ompa,\ompe)
=2\sum_{j=1}^{\infty}\frac{1}{j}
\Delta z_{\alpha,+}(j\beta;\ompa,\ompe)~.
\end{equation}
The coefficient of the term linear in $\beta$ in the asymptotic expansion of \eqref{eq:monpleth} is obtained from the term linear in $u$ in \eqref{eq:monsmall}, together with the factor $\zeta_R(0)=-1/2$. We therefore obtain
\begin{equation}
\label{eq:monbeta}
\begin{split}
\ln Z_{\rm def}^{D}\Big|_{\beta^1}
&=-\frac{\eta^2\big(1+3\ompe^2\big)+\eta\big(1+\ompa^2\big)}
{12\big(1-\ompa^2\big)}\\
&=-\frac{\eta^2}{24}
-\frac{(\eta^2+2\eta)U+6\eta^2V}
{24\big(1-\ompa^2\big)}~,
\end{split}
\end{equation}
where $U$ and $V$ are defined in \eqref{eq:UVHdef}. Comparing this expression with the thermal effective action \eqref{eq:fullq2action}, together with the anomaly contribution in \eqref{zdefD}, we can identify
\begin{equation}
\label{eq:moncoeff}
b=\frac{\eta^2}{2}~,\qquad
C_U=-\frac{\eta^2+2\eta}{24}~,\qquad
C_V=-\frac{\eta^2}{4}~.
\end{equation}
The defect anomaly coefficients for the regular monodromy defect ($\xi=\tilde\xi=0$) were independently computed in \cite[table~1]{Bianchi:2021Monodromy} and are given by
\begin{equation}
\label{eq:monanomaly}
b=\frac12\alpha^2(1-\alpha)^2~,\qquad
d_1=d_2=\frac32\alpha^2(1-\alpha)^2~.
\end{equation}
We see that the value of $b$ obtained from the thermal partition function agrees precisely with the independently computed anomaly coefficient.

Alternatively, following the prescription \eqref{eq:mainresult}, we can directly evaluate \eqref{eq:monbeta} at the special angular point $\ompa=i$ and $\ompe=0$, at which both $U$ and $V$ vanish. This gives
\begin{equation}
\ln Z_{\rm def}^{D}(\beta;i,0)\Big|_{\beta^1}
=-\frac{\eta^2}{24}=-\frac{b}{12}~,
\end{equation}
providing an explicit check of the anomaly extraction at imaginary angular velocity.

It is also interesting to understand the higher-order terms in the high-temperature expansion. From \eqref{eq:monNfull}, one can see that $N_\alpha(-u;\ompe)=-N_\alpha(u;-\ompe)$. Consequently, the symmetrized single-particle partition function satisfies
\begin{equation}
\Delta z_{\alpha,+}(-u;\ompa,\ompe)
=-\Delta z_{\alpha,+}(u;\ompa,\ompe)~.
\end{equation}
Thus, the higher-order terms in \eqref{eq:monsmall} occur at orders $u^3,u^5,\ldots$. Their contributions to the analytic high-temperature expansion of \eqref{eq:monpleth} are proportional to $\zeta_R(-2k)=0$ for $k\geq1$. Therefore, all analytic contributions at orders $\beta^3,\beta^5,\ldots$ vanish for the free scalar monodromy defect. In particular, all four-derivative coefficients $C_{UU}$, $C_{UV}$, $C_{VV}$ and $C_H$ vanish in this example. We emphasize that the above analysis concerns the local contributions to the high-temperature expansion of the defect partition function. In free theories, thermal zero modes can give rise to nonlocal contributions which are not captured by the local thermal effective action. The $\mathbb{Z}_2$ relation derived in this work is understood within the regime of validity of the local effective description. Any temperature-independent contribution to the defect partition function does not affect the extraction of $b$, which is determined by the term linear in $\beta$ in $\ln Z_{\rm def}^{D}$.

\subsection{Singular monodromy defect}

Let us now consider a different conformal boundary condition at the monodromy defect, corresponding to the singular defect with $\xi=1$ and $\tilde\xi=0$ in the notation of \cite{Bianchi:2021Monodromy}. In this case, the regular radial behaviour of the $m=0$ mode, proportional to $\rho^\alpha$, where $\rho$ denotes the distance from the defect, is replaced by the singular behaviour $\rho^{-\alpha}$ \cite{Giombi:2021uae}. Consequently, the corresponding tower in the single-particle spectrum is modified by replacing $\alpha$ with $-\alpha$ in its energy, while its transverse angular momentum remains unchanged.

At $\ompe=0$, the effect of this replacement on the transverse angular sum \eqref{eq:monNfull} is simply\footnote{For nonzero transverse angular velocity, the corresponding replacement is $N_\alpha(u;\ompe)\rightarrow N_\alpha(u;\ompe)+2e^{\alpha\ompe u}\sinh(\alpha u)$.}
\begin{equation}
N_\alpha(u;0)\longrightarrow N_\alpha(u;0)+2\sinh(\alpha u)~.
\end{equation}
Substituting this additional contribution into \eqref{eq:monz}, the change in the single-particle partition function is
\begin{equation}
\begin{split}
\delta z_\alpha(u;\ompa,0)
&=\frac{\sinh(\alpha u)}
{\cosh u-\cosh(\ompa u)}\\
&=\frac{2\alpha}{\big(1-\ompa^2\big)u}
+\frac{2\alpha^3-\alpha\big(1+\ompa^2\big)}
{6\big(1-\ompa^2\big)}u+\cO\big(u^3\big)~.
\end{split}
\end{equation}
Following the same procedure as for the regular defect, we obtain the change in the coefficient of the term linear in $\beta$,
\begin{equation}
\label{eq:monsingular-shift}
\delta\ln Z_{\rm def}^{D}\Big|_{\beta^1}
=-\frac{\alpha^3}{6}
+\frac{\alpha-\alpha^3}{6}\frac{U}{1-\ompa^2}~.
\end{equation}
Comparing with the thermal effective action, we find that changing the boundary condition shifts the defect anomaly coefficient and the Weyl-invariant coefficient $C_U$ by
\begin{equation}
\delta b=2\alpha^3~,\qquad
\delta C_U=\frac{\alpha-\alpha^3}{6}~.
\end{equation}
Combining this with the regular defect result \eqref{eq:moncoeff}, we obtain
\begin{equation}
\label{eq:monsingular-b}
b_{\rm sing}=\frac12\alpha^2(1-\alpha)^2+2\alpha^3~,
\end{equation}
which agrees with the independently computed anomaly coefficient in \cite[table~1]{Bianchi:2021Monodromy}.

In particular, at the special angular point $\ompa=i$ and $\ompe=0$, the Weyl-invariant contribution in \eqref{eq:monsingular-shift} vanishes, and the complete coefficient of $\beta$ becomes
\begin{equation}
\label{eq:monsingular-test}
\ln Z_{\rm def}^{D}(\beta;i,0)\Big|_{\beta^1}
=-\frac{1}{12}\!\left[\frac12\alpha^2(1-\alpha)^2+2\alpha^3\right]
=-\frac{b_{\rm sing}}{12}~.
\end{equation}
Thus, although changing the conformal boundary condition at the defect modifies both the defect anomaly coefficient and the coefficients of the Weyl-invariant thermal effective action, the prescription \eqref{eq:mainresult} continues to isolate the defect Euler anomaly coefficient.
\subsection{Holographic surface defect in doubly rotating Kerr--AdS$_5$}
\label{sec:holography}

We will now test the $\mathbb Z_2$ relation \eqref{eq:centralD} and the structure of the Weyl-invariant defect thermal effective action using a holographic surface defect. For this purpose, we consider a constant-tension probe brane in the background of a doubly rotating Kerr--AdS$_5$ black hole. We will keep both angular velocities of the black hole nonzero and show that the $\mathbb Z_2$ relation can be obtained directly from the thermodynamic relations of the Kerr--AdS$_5$ black hole.

\subsubsection{Defect partition function}

We consider an AdS$_3$ probe brane with tension $T_{\rm br}$ whose boundary coincides with the defect worldvolume $\mathcal W_\Sigma$. The anomaly coefficients for this defect are known independently and are given by \cite{Jensen:2018Entropy}
\begin{equation}
\label{eq:probeanomaly}
b=d_1=d_2=6\pi L^3T_{\rm br}~,
\end{equation}
where $L$ is the AdS$_3$ radius. We work to leading order in the probe approximation and measure all bulk coordinates and rotation parameters in units of $L$.

Let us denote the Kerr rotation parameters along and transverse to the defect by $c$ and $a$, respectively. The radial function of the doubly rotating Kerr--AdS$_5$ metric is given by \cite{Hawking:1998kw,Gibbons:2004ai}
\begin{equation}
\label{eq:kerrdelta}
\Delta_r=\frac{(r^2+a^2)(r^2+c^2)(1+r^2)}{r^2}-2m~,\qquad
\Delta_r(r_+)=0~,
\end{equation}
where $m$ is the mass parameter and $r_+$ denotes the outer horizon.

The probe brane is located at $\theta=0$, where the transverse rotation circle collapses. Since this submanifold is the fixed locus of the transverse rotation, it is totally geodesic and therefore solves the equation of motion of the constant-tension probe brane. Defining $\Xi_c=1-c^2$, the induced Lorentzian metric on the AdS$_3$ brane, in coordinates nonrotating at infinity, is given by
\begin{equation}
\label{eq:kerrinduced}
\begin{split}
\frac{ds_{\rm br}^2}{L^2}
={}&-\frac{1+r^2}{\Xi_c}dt^2
+\frac{r^2+c^2}{\Xi_c}d\phi^2
+\frac{2m}{(r^2+a^2)\Xi_c^2}(dt-c\,d\phi)^2+\frac{r^2+a^2}{\Delta_r}dr^2~.
\end{split}
\end{equation}
The determinant of the $(t,\phi)$ part of the induced metric satisfies
\begin{equation}
-\frac{1}{L^4}\!\left[g_{tt}^{\rm br}g_{\phi\phi}^{\rm br}
-\left(g_{t\phi}^{\rm br}\right)^2\right]
=\frac{r^2\Delta_r}{(r^2+a^2)\Xi_c^2}~.
\end{equation}
Consequently, after Wick rotation, the volume element of the induced metric is particularly simple,
\begin{equation}
\label{eq:kerrbrvolume}
\sqrt{\det g_{\rm br}^{\rm E}}=\frac{L^3r}{\Xi_c}~.
\end{equation}
Since we are interested in the bulk-subtracted defect partition function \eqref{eq:ZD}, it is convenient to subtract the probe action in thermal AdS from that in the Kerr--AdS background. This simultaneously removes the ultraviolet divergence of the probe action and the contribution of the cylinder vacuum energy. To perform the subtraction, we introduce the radial coordinate $y$ associated with the round conformal representative at the boundary. On the probe brane, it is related to the Kerr radial coordinate by
\begin{equation}
\label{eq:kerrroundradius}
y^2=\frac{r^2+c^2}{\Xi_c}~,\qquad\Rightarrow~~
y\,dy=\frac{r\,dr}{\Xi_c}~.
\end{equation}
In particular, the horizon is located at
\begin{equation}
\label{eq:kerryplus}
y_+^2=\frac{r_+^2+c^2}{1-c^2}~.
\end{equation}
Introducing a common radial cutoff $y=\Lambda$ and keeping the same boundary thermal and angular identifications in both geometries, the two probe actions are given by
\begin{equation}
\begin{split}
I_{\rm br}^{\rm Kerr}(\Lambda)
&=T_{\rm br}\int_{\rm Kerr} d\tau d\phi dr\, \sqrt{\det g_{\rm br}^{\rm E}}\\&=2\pi\beta T_{\rm br}L^3\int_{y_+}^{\Lambda}y\,dy
=\pi\beta T_{\rm br}L^3\!\left(\Lambda^2-y_+^2\right)~,\\
I_{\rm br}^{\rm AdS}(\Lambda)
&=T_{\rm br}\int_{\rm AdS} d\tau d\phi dr\, \sqrt{\det g_{\rm br}^{\rm E}}\\&=2\pi\beta T_{\rm br}L^3\int_0^\Lambda y\,dy
=\pi\beta T_{\rm br}L^3\Lambda^2~.
\end{split}
\end{equation}
The difference between the induced cutoff metrics in the two geometries, relative to their leading asymptotic behaviour, is of order $\Lambda^{-4}$. Thus, matching the cutoff thermal identifications does not introduce any additional finite contribution to the difference of the probe actions.

We can therefore obtain the defect partition function
$Z_{\rm def}^{D}$ directly from the finite difference \cite{Karch:2005ms},
\begin{equation}
\begin{split}
\ln Z_{\rm def}^{D}
&=-\lim_{\Lambda\to\infty}
\left[I_{\rm br}^{\rm Kerr}(\Lambda)-I_{\rm br}^{\rm AdS}(\Lambda)\right]\\
&=\pi\beta T_{\rm br}L^3y_+^2~.
\end{split}
\end{equation}
Using \eqref{eq:probeanomaly} and \eqref{eq:kerryplus}, we obtain
\begin{equation}
\label{eq:kerrdefpartition}
\frac{\ln Z_{\rm def}^{D}}{\beta}
=\frac{b}{6}\left(\frac{r_+^2+c^2}{1-c^2}\right)~.
\end{equation}
Notice that although the transverse rotation parameter $a$ does not explicitly appear in \eqref{eq:kerrdefpartition}, the horizon radius $r_+$ depends on both angular velocities. Thus, the partition function contains nontrivial dependence on both $\ompa$ and $\ompe$.

\subsubsection{Boundary partition function and $\mathbb Z_2$ symmetry}

Following \cite{Advant:2026zft}, it is convenient to introduce the following black hole variables,
\begin{equation}\label{eq:qvariables}
q_0\equiv\frac{1}{r_+}~,\qquad
q_1\equiv\frac{c}{r_+}~,\qquad
q_2\equiv\frac{a}{r_+}~.
\end{equation}
The temperature and angular velocities of the doubly rotating Kerr--AdS$_5$ black hole, measured in the frame nonrotating at infinity, can then be expressed as \cite{Gibbons:2004ai}
\begin{equation}
\label{eq:kerrthermo}
\begin{aligned}
\beta&=\frac{2\pi q_0\!\left(1+q_1^2\right)\!\left(1+q_2^2\right)}{\Xi}~,\\
\beta\ompa&=\frac{2\pi q_1\!\left(1+q_0^2\right)\!\left(1+q_2^2\right)}{\Xi}~,\\
\beta\ompe&=\frac{2\pi q_2\!\left(1+q_0^2\right)\!\left(1+q_1^2\right)}{\Xi}~,
\end{aligned}
\end{equation}
where
\begin{equation}
\Xi\equiv 2+q_0^2+q_1^2+q_2^2-q_0^2q_1^2q_2^2~.
\end{equation}
In terms of these variables, the holographic defect partition function obtained in \eqref{eq:kerrdefpartition} takes the following form,
\begin{equation}
\label{eq:kerrdefpartitionq}
\frac{\ln Z_{\rm def}^{D}}{\beta}
=\frac{b}{6}\left(\frac{1+q_1^2}{q_0^2-q_1^2}\right)~.
\end{equation}
Recall that the $\mathbb Z_2$ operation $\Rop$ introduced in \eqref{eq:Rlambda_original} exchanges $\beta$ and $\beta\ompa$ while keeping $\beta\ompe$ fixed. Since $\Xi$ is symmetric under the exchange of $q_0$ and $q_1$, it follows from \eqref{eq:kerrthermo} that the boundary operation $\Rop$ is realized in the black hole variables as
\begin{equation}
\Rop:\qquad
(q_0,q_1,q_2)\longrightarrow(q_1,q_0,q_2)~.
\end{equation}
Applying this operation to the holographic defect partition function \eqref{eq:kerrdefpartitionq}, we obtain
\begin{equation}
\Rop\circ\left[\frac{\ln Z_{\rm def}^{D}}{\beta}\right]
=\frac{b}{6}\left(\frac{1+q_0^2}{q_1^2-q_0^2}\right)~.
\end{equation}
Consequently,
\begin{equation}
\label{eq:kerrexactorbit}
\begin{split}
(1+\Rop)\circ\left[\frac{\ln Z_{\rm def}^{D}}{\beta}\right]
&=\frac{b}{6}\left(
\frac{1+q_1^2}{q_0^2-q_1^2}
+\frac{1+q_0^2}{q_1^2-q_0^2}
\right)\\
&=-\frac{b}{6}~.
\end{split}
\end{equation}
This precisely reproduces the anomaly equation \eqref{eq:centralD} obtained from the defect thermal effective action. Interestingly, the holographic relation holds exactly on the analytically continued classical black hole saddle, without performing a high-temperature expansion.
\subsection{Test of algebraic constraints}
In this subsection, we will check the algebraic relation for various cases. We start with the free scalar defect. Expanding \eqref{eq:monpleth} in the derivative expansion at high temperature, we can write
\begin{equation}
\label{eq:scalarhtomeg}
\begin{aligned}
\ln Z_{\rm def}^{D}
=-\frac{1}{\beta x_\parallel}\!
\left[
\frac{\pi^2\eta}{3}+\beta^2\left(
\frac{\eta+2\eta^2}{6}
-\frac{\eta}{12}x_\parallel
-\frac{\eta^2}{4}x_\perp
\right)
+\cdots+\textrm{non-pert}\right]~.
\end{aligned}
\end{equation}
Comparing
\eqref{eq:scalarhtomeg} with \eqref{eq:defhtomeg},
we obtain
\begin{equation}
\label{eq:scalarcoefficients}
a^{\rm def}_{0,0,0}=\frac{\pi^2\eta}{3}~,\qquad a^{\rm def}_{0,0,1}=\frac{\eta+2\eta^2}{6}~,
\qquad
a^{\rm def}_{1,0,0}=-\frac{\eta}{12}~,
\qquad
a^{\rm def}_{0,1,0}=-\frac{\eta^2}{4}~.
\end{equation}
Hence, we find
\begin{equation}
\begin{aligned}
a^{\rm def}_{0,0,1}
+2a^{\rm def}_{1,0,0}
+a^{\rm def}_{0,1,0}
&=\frac{\eta+2\eta^2}{6}
-\frac{\eta}{6}
-\frac{\eta^2}{4}\\[2mm]
&=\frac{\eta^2}{12}
=\frac{b}{6}~,
\end{aligned}
\end{equation}
which is in perfect agreement with the first equation
in \eqref{eq:algebratcconstraint}. 

Next, we will check algebraic $b$-anomaly equation for AdS$_3$ probe brane. After inverting the relations \eqref{eq:qvariables} and \eqref{eq:kerrthermo}, the high-temperature expansion for $q_0$ and $q_1$ in terms of the thermodynamic variables $\left(\beta,\omega_{\parallel},\omega_{\perp}\right)$ are given by
\begin{equation}
\label{eq:kerrthermoinverse}
\begin{aligned}
q_0 &= \frac{\beta}{\pi}
+\frac{\beta^3}{2\pi^3}
\left(1-\omega_{\parallel}^2-\omega_{\perp}^2\right)
+\cdots~,\\[2mm]
q_1 &= \frac{\beta\omega_{\parallel}}{\pi}
+\frac{\beta^3\omega_{\parallel}}{2\pi^3}
\left(\omega_{\parallel}^2-\omega_{\perp}^2-1\right)
+\cdots~.
\end{aligned}
\end{equation}
Substituting the above expressions in \eqref{eq:kerrdefpartitionq}, we can write
\begin{equation}\label{eq:kerrdefpartitionqexpand}
\begin{split}
\ln Z_{\rm def}^{D}
&=\frac{b}{6}\beta\left(\frac{1+q_1^2}{q_0^2-q_1^2}\right)\\&=-\frac{1}{\beta x_{\parallel}}\!
\left[
-\frac{\pi^2 b}{6}
+\frac{b}{6}\beta^2 x_{\perp}
+\cdots
\right]~.    
\end{split}    
\end{equation}
From the above expansion, we can read off the following coefficients
\begin{equation}
a^{\rm def}_{0,0,0} = -\frac{\pi^2b}{6}~,\qquad
a^{\rm def}_{0,0,1} = 0~,\qquad
a^{\rm def}_{1,0,0} = 0~,\qquad
a^{\rm def}_{0,1,0} = \frac{b}{6}~.    
\end{equation}
Here also, we find
\begin{equation}
\begin{aligned}
a^{\rm def}_{0,0,1}
+2a^{\rm def}_{1,0,0}
+a^{\rm def}_{0,1,0}
=\frac{b}{6}~,
\end{aligned}
\end{equation}
which agrees with the first equation in \eqref{eq:algebratcconstraint}. 

\section{Discussion}
The thermal partition function of a conformal field theory, as a function of temperature and chemical potentials, exhibits remarkable universal features~\cite{Cardy:1986ie, Anand:2025Semi, Komargodski:2026ain, Bajaj:2024utv, Kim:2023sig}.
In this work, we have constructed the thermal effective action in the presence of a two-dimensional conformal defect on $S^1\times S^3$ and used it to determine the angular dependence of the high-temperature partition function to all orders in the derivative expansion. This is made possible by the finite number of independent Weyl-invariant geometric data on this background, owing to the conformal flatness of the ambient spacetime, the totally geodesic embedding of the defect and the symmetries of the rotating geometry.

Interestingly, we find that the defect Weyl anomaly coefficient $b$ can be extracted directly from the thermal partition function by exploiting a $\mathbb Z_2$ transformation of the angular chemical potentials. Alternatively, the same coefficient can be obtained by evaluating the partition function at the special values $\omega_\parallel=i$ and $\omega_\perp=0$. These prescriptions are particularly useful as they establish a relation between the defect Weyl anomaly, a quantity conventionally defined through the response to background curvature, and the thermal partition function, which admits a microscopic state-counting interpretation.

We have tested our prescription in the theory of a free conformally coupled scalar and in the strong-coupling regime of a holographic CFT, finding agreement with the known values of the defect anomaly coefficient $b$. It would be interesting to extend these checks to interacting theories in which defect observables can be computed at finite coupling or within a controlled large-$N$ expansion. Natural candidates include surface defects in the critical $O(N)$ model~\cite{Trepanier:2023ON} and surface operators in $\mathcal N=4$ super Yang--Mills theory at finite 't Hooft coupling~\cite{Choi:2024Surface}. A further interesting direction would be to extend our analysis to three-dimensional Chern--Simons matter theories in the presence of conformal boundaries~\cite{Berman:2009Boundary}.

It would also be interesting to investigate whether other Weyl anomaly coefficients can be extracted from thermal partition functions using similar techniques. In particular, relaxing the assumption of conformal flatness of the ambient geometry opens up the possibility of extracting the bulk $c$-anomaly coefficient.

\section*{Acknowledgments}

We would like to thank S. Minwalla and V. Mishra for very useful discussions. We would also like to thank S. Minwalla for comments on the manuscript. The work of PR was supported by the Department of Atomic Energy, Government of India, under Project Identification Number RTI-4012 and the Infosys Endowment for the study of the Quantum Structure of Spacetime.

\paragraph{Statement on use of AI:}
The original ideas and computations developed in this work are solely those of the authors. Following the main analysis and calculations Anthropic's Claude (Claude Opus 5.5) was used to refine arguments, cross-check calculations, and assist in drafting and reviewing the manuscript. The authors take full responsibility for the content of this paper. 

\appendix
\section{Completeness of the Weyl-invariant defect data}
\label{app:finite}

In this appendix, we establish that the three Weyl-invariant quantities introduced in \eqref{eq:three-local-invariants} are sufficient to construct the local parity-even scalar $\mathcal I_\Sigma$ at arbitrary derivative order on the rotating great-circle background.

\subsection{Reduction to finite tensorial data}
\label{app:finite-closure}

In the presence of a defect, we have additional Weyl-covariant tensors associated with the intrinsic and extrinsic geometry of the defect. However, these tensors vanish for the great-circle defect according to \eqref{eq:weylcovdefectzero}. Moreover, the tangential Weyl-covariant derivatives of the defect projectors vanish as shown in \eqref{eq:projderzero}. Therefore, the local geometric data available for constructing $\mathcal I_\Sigma$ are
\begin{equation}
g_{\mu\nu}~,\qquad v^\mu~,\qquad \Omega_{\mu\nu}~,\qquad \mathcal S_{\mu\nu}~,\qquad Q^\mu{}_\nu~,\qquad P^\mu{}_\nu~,\qquad N^\mu{}_\nu~,
\end{equation}
together with the Weyl-covariant derivatives of the ambient tensors. At higher derivative orders, one can in principle construct an arbitrarily large number of tensors,
\begin{equation}
D_\alpha\Omega_{\mu\nu}~,\qquad D_\alpha\mathcal S_{\mu\nu}~,\qquad D_\alpha D_\beta\mathcal S_{\mu\nu}~,\qquad\ldots~.
\end{equation}
The reduction of these ambient tensors on a conformally flat background admitting a conformal Killing vector was established in \cite{Advant:2026Ztoa}. Let us briefly recall the relevant identities. We define
\begin{equation}
\label{eq:finite-defB}
\mathcal B_\mu\equiv\mathcal S_{\mu\nu}v^\nu~,\qquad \mathcal S\equiv\mathcal S^\mu{}_\mu~.
\end{equation}
The Weyl-covariant Killing equation and the conformal Killing-vector identity imply
\begin{equation}
\label{eq:finite-firstv}
D_\mu v_\nu=\frac12\Omega_{\mu\nu}~,\qquad v^\mu\Omega_{\mu\nu}=0~,\qquad D_\alpha\Omega_{\mu\nu}=2\mathcal R_{\nu\mu\alpha}^{~~~~\,\lambda}v_\lambda~.
\end{equation}
Since the ambient Weyl tensor vanishes, the Weyl-covariant Riemann tensor is determined entirely by the Schouten tensor,
\begin{equation}
\label{eq:finite-riemann}
\mathcal R_{\mu\nu\rho\sigma}=g_{\mu\rho}\mathcal S_{\nu\sigma}-g_{\nu\rho}\mathcal S_{\mu\sigma}-g_{\mu\sigma}\mathcal S_{\nu\rho}+g_{\nu\sigma}\mathcal S_{\mu\rho}~.
\end{equation}
Contracting the conformal Killing-vector identity with the thermal vector and using \eqref{eq:finite-riemann}, one obtains \cite{Advant:2026Ztoa}
\begin{equation}
\label{eq:finite-Schoutenid}
v^2\mathcal S_{\mu\nu}=-\frac14\big(\Omega^2\big)_{\mu\nu}+v_\mu\mathcal B_\nu+v_\nu\mathcal B_\mu+\frac{g_{\mu\nu}}{2}\left[v^2\mathcal S+\frac14\tr\!\big(\Omega^2\big)\right]~,
\end{equation}
where $\big(\Omega^2\big)^\mu{}_\nu=\Omega^\mu{}_\rho\Omega^\rho{}_\nu$. Furthermore, using the vanishing of the Cotton tensor and the invariance of the curvature under the flow generated by $v^\mu$, one obtains
\begin{equation}
\label{eq:finite-derivatives}
D_\alpha\mathcal B_\mu=-\frac12\mathcal S_{\alpha\nu}\Omega_\mu{}^\nu~,\qquad D_\mu\mathcal S=-\frac{3}{v^2}\Omega_\mu{}^\nu\mathcal B_\nu~.
\end{equation}
Repeated application of \eqref{eq:finite-firstv}, \eqref{eq:finite-Schoutenid} and \eqref{eq:finite-derivatives} allows us to express all higher Weyl-covariant derivatives of the ambient tensors algebraically in terms of
\begin{equation}
\label{eq:finite-ambientset}
g_{\mu\nu}~,\qquad v^\mu~,\qquad \Omega_{\mu\nu}~,\qquad \mathcal S~,\qquad \mathcal B_\mu~,
\end{equation}
with appropriate powers of $v^2$. Since these identities hold throughout the ambient geometry, the reduction applies to derivatives both along and normal to the defect.

The classification of scalar contractions, however, differs from that of the bulk theory. First, the projectors $Q^\mu{}_\nu$, $P^\mu{}_\nu$ and $N^\mu{}_\nu$ allow additional contractions of the tensors in \eqref{eq:finite-ambientset}. Second, the identities involving ambient total derivatives cannot in general be used to eliminate defect-localized scalars. For example, the identity
\begin{equation}
\label{eq:finite-Bdivergence}
4\mathcal B^2=-D_\mu\big(\Omega^{\mu\nu}\mathcal B_\nu\big)+v^2\mathcal S^2
\end{equation}
was used in \cite{Advant:2026Ztoa} to eliminate $\mathcal B^2$ from the bulk thermal effective action up to total derivatives. In the presence of a defect, the ambient divergence in \eqref{eq:finite-Bdivergence} can contain derivatives normal to the defect and therefore need not integrate to zero over $\mathcal W_\Sigma$. We will now classify the independent scalar contractions of the tensors in \eqref{eq:finite-ambientset} in the presence of the defect projectors.
\subsection{Evaluation of the Weyl-invariant scalar contractions}

Let us now evaluate the independent scalar contractions of the tensors in \eqref{eq:finite-ambientset} on the rotating great-circle background. Using \eqref{eq:v2} and \eqref{eq:sigmadef}, we have
\begin{equation}
f=1-\ompa^2+\big(\ompa^2-\ompe^2\big)y_i y_i+\mathcal O(y^4)~,\qquad
\mathcal A_\mu=\frac{1}{2f}\partial_\mu f~.
\end{equation}
Consequently, on the defect,
\begin{equation}
\mathcal A_\mu\Big|_\Sigma=0~,\qquad
\nabla_i\mathcal A_j\Big|_\Sigma=\frac{\ompa^2-\ompe^2}{1-\ompa^2}\delta_{ij}~,\qquad
\nabla_a\mathcal A_\mu\Big|_\Sigma=0~.
\end{equation}
The Weyl-covariant Schouten tensor is related to the ordinary Schouten tensor $S_{\mu\nu}$ by
\begin{equation}
\mathcal S_{\mu\nu}=S_{\mu\nu}+\nabla_\mu\mathcal A_\nu+\mathcal A_\mu\mathcal A_\nu-\frac12g_{\mu\nu}\mathcal A^2~.
\end{equation}
Using $S_{\mu\nu}\big|_\Sigma=\frac12\mathrm{diag}(-1,1,1,1)$, we obtain
\begin{equation}
\label{eq:finite-Schoutencomponents}
\mathcal S_{\tau\tau}=-\frac12~,\qquad
\mathcal S_{\phi\phi}=\frac12~,\qquad
\mathcal S_{ij}=\left(\frac12+\frac{\ompa^2-\ompe^2}{1-\ompa^2}\right)\delta_{ij}~,
\end{equation}
with all off-diagonal components vanishing. In particular, the Weyl-invariant contraction of the Schouten trace is
\begin{equation}
\label{eq:finite-Strace}
v^2\mathcal S=\beta^2\big(1+\ompa^2-2\ompe^2\big)~.
\end{equation}
Since $\mathcal A_\mu\big|_\Sigma=0$, the Weyl-covariant vorticity on the defect reduces to $\Omega_{\mu\nu}=2\nabla_{\mu}v_{\nu}$. Using \eqref{eq:vdef} and \eqref{eq:perp_basis}, we obtain
\begin{equation}
\Omega_{ab}=0~,\qquad \Omega_{ai}=0~,\qquad \Omega_{12}=-2i\beta\ompe~.
\end{equation}
Thus, the vorticity has support only in the normal directions and satisfies
\begin{equation}
\label{eq:finite-normalCH}
Q\Omega=P\Omega=0~,\qquad N\Omega=\Omega N=\Omega~,\qquad
\big(\Omega^2\big)^\mu{}_\nu=\frac12\tr\!\big(\Omega^2\big)N^\mu{}_\nu~,
\end{equation}
where
\begin{equation}
\tr\!\big(\Omega^2\big)=\tr_\perp\!\big(\Omega^2\big)=8\beta^2\ompe^2~.
\end{equation}
Let us first consider the two-derivative scalar contractions allowed by the defect projectors. Contracting \eqref{eq:finite-Schoutenid} with $Q^{\mu\nu}$, $P^{\mu\nu}$ and $N^{\mu\nu}$ and using \eqref{eq:finite-normalCH}, we obtain
\begin{equation}
\label{eq:finite-projected-Schouten}
\begin{aligned}
v^2Q^{\mu\nu}\mathcal S_{\mu\nu}&=-\frac12v^2\mathcal S-\frac18\tr\!\big(\Omega^2\big)~,\qquad
v^2P^{\mu\nu}\mathcal S_{\mu\nu}=\frac12v^2\mathcal S+\frac18\tr\!\big(\Omega^2\big)~,\\
v^2N^{\mu\nu}\mathcal S_{\mu\nu}&=v^2\mathcal S~.
\end{aligned}
\end{equation}
Therefore, the three projected contractions are determined entirely by $v^2\mathcal S$ and $\tr\!\big(\Omega^2\big)$. In terms of the generators introduced in \eqref{eq:three-local-invariants}, we have
\begin{equation}
\label{eq:finite-XYrelations}
\mathcal X=v^2\mathcal S+\frac14\tr\!\big(\Omega^2\big)=\beta^2\big(1+\ompa^2\big)~,\qquad
\mathcal Y=\frac18\tr\!\big(\Omega^2\big)=\beta^2\ompe^2~.
\end{equation}
Equation \eqref{eq:finite-projected-Schouten} then takes the form
\begin{equation}
v^2Q^{\mu\nu}\mathcal S_{\mu\nu}=-\frac{\mathcal X}{2}~,\qquad
v^2P^{\mu\nu}\mathcal S_{\mu\nu}=\frac{\mathcal X}{2}~,\qquad
v^2N^{\mu\nu}\mathcal S_{\mu\nu}=\mathcal X-2\mathcal Y~.
\end{equation}
Thus, the additional contractions allowed by the defect projectors do not generate any new independent two-derivative scalar.

At four derivatives, we consider the scalar contractions quadratic in $\mathcal B_\mu=\mathcal S_{\mu\nu}v^\nu$. Since $\mathcal S_{ia}=0$ and $v^i=0$ on the defect, we have
\begin{equation}
\label{eq:finite-Bnormal}
N^\mu{}_\nu\mathcal B^\nu=0~,\qquad
\Omega^{\mu\nu}\mathcal B_\nu=0~.
\end{equation}
Furthermore, using \eqref{eq:finite-Schoutencomponents}, we obtain
\begin{equation}
v^\mu\mathcal B_\mu=-\frac{\beta^2}{2}\big(1+\ompa^2\big)~,\qquad
v^2\mathcal B^2=\frac{\beta^4}{4}\big(1-\ompa^2\big)^2~.
\end{equation}
The projected contractions are therefore given by
\begin{equation}
\label{eq:finite-projected-B}
\begin{aligned}
v^2Q^{\mu\nu}\mathcal B_\mu\mathcal B_\nu&=\big(v^\mu\mathcal B_\mu\big)^2=\frac{\mathcal X^2}{4}~,\\
v^2P^{\mu\nu}\mathcal B_\mu\mathcal B_\nu&=v^2\mathcal B^2-\big(v^\mu\mathcal B_\mu\big)^2=-\beta^4\ompa^2~,\qquad
v^2N^{\mu\nu}\mathcal B_\mu\mathcal B_\nu=0~.
\end{aligned}
\end{equation}
While the first contraction is determined by $\mathcal X^2$, the second gives the four-derivative generator
\begin{equation}
\label{eq:finite-Heval}
\mathcal H=-v^2P^{\mu\nu}\mathcal B_\mu\mathcal B_\nu=\beta^4\ompa^2~.
\end{equation}
In particular, we have
\begin{equation}
\label{eq:finite-Bsquare}
v^2\mathcal B^2=\frac{\mathcal X^2}{4}-\mathcal H~,\qquad
v^2\mathcal B_\mu\big(\Omega^2\big)^{\mu\nu}\mathcal B_\nu=0~.
\end{equation}
Using \eqref{eq:finite-XYrelations} and \eqref{eq:finite-Bsquare} in the ambient identity \eqref{eq:finite-Bdivergence}, we also obtain
\begin{equation}
\label{eq:finite-evaluated-divergence}
v^2D_\mu\big(\Omega^{\mu\nu}\mathcal B_\nu\big)\Big|_\Sigma=4\big(\mathcal H-\mathcal X\mathcal Y+\mathcal Y^2\big)~.
\end{equation}
Although $\Omega^{\mu\nu}\mathcal B_\nu$ vanishes on the defect, its normal derivatives need not vanish. Equation \eqref{eq:finite-evaluated-divergence} therefore illustrates explicitly why an ambient total derivative cannot be discarded in the defect thermal effective action.

We have thus obtained the three Weyl-invariant scalar structures
\begin{equation}
\mathcal X=\beta^2\big(1+\ompa^2\big)~,\qquad
\mathcal Y=\beta^2\ompe^2~,\qquad
\mathcal H=\beta^4\ompa^2~,
\end{equation}
whose sufficiency at arbitrary derivative order will be established in the following subsection.

\subsection{Completeness and independence of the scalar structures}
\label{app:finite-ringproof}

We will now show that no additional independent scalar is generated at higher derivative orders. According to the reduction established in subsection~\ref{app:finite-closure}, it is sufficient to consider algebraic contractions of the tensors in \eqref{eq:finite-ambientset} with the defect projectors. To account for the Weyl weights, it is convenient to perform the contractions using the Weyl-invariant combinations $g_{\mu\nu}/v^2$ and $v^2g^{\mu\nu}$. Thus, the sufficient Weyl-invariant tensorial data can be organized as
\begin{equation}
v^\mu~,\qquad \Omega^\mu{}_\nu~,\qquad \mathcal B_\mu~,\qquad v^2\mathcal S~,\qquad Q^\mu{}_\nu~,\qquad P^\mu{}_\nu~,\qquad N^\mu{}_\nu~.
\end{equation}
The scalar $v^2\mathcal S$ is already determined by \eqref{eq:finite-XYrelations},
\begin{equation}
v^2\mathcal S=\mathcal X-2\mathcal Y~.
\end{equation}
It therefore remains to classify the contractions involving the thermal vector, $\mathcal B_\mu$, the vorticity and the defect projectors. The projectors satisfy
\begin{equation}
\begin{split}
&Q^2=Q~,\qquad P^2=P~,\qquad N^2=N~,\\&QP=QN=PN=0~,\qquad Q+P+N=\mathbf 1~,    
\end{split}
\end{equation}
with
\begin{equation}
\tr Q=\tr P=1~,\qquad \tr N=2~,\qquad Qv=v~,\qquad Pv=Nv=0~.
\end{equation}
Furthermore, using \eqref{eq:finite-normalCH} and \eqref{eq:finite-XYrelations}, we have
\begin{equation}
Q\Omega=P\Omega=0~,\qquad N\Omega=\Omega N=\Omega~,\qquad \Omega^2=4\mathcal Y N~.
\end{equation}
Consequently, arbitrary powers of the vorticity can be reduced to
\begin{equation}
\Omega^{2k}=(4\mathcal Y)^kN\quad (k\geq1)~,\qquad \Omega^{2k+1}=(4\mathcal Y)^k\Omega\quad (k\geq0)~.
\end{equation}
Since the trace of an antisymmetric tensor vanishes, we obtain
\begin{equation}
\tr\!\big(\Omega^{2k}\big)=2(4\mathcal Y)^k~,\qquad \tr\!\big(\Omega^{2k+1}\big)=0~,
\end{equation}
where $k\geq1$ in the first expression. Thus, all traces involving arbitrary products of the vorticity and the defect projectors are polynomials in $\mathcal Y$.

Let us now consider contractions involving the vectors $v^\mu$ and $\mathcal B_\mu$. From \eqref{eq:finite-firstv} and \eqref{eq:finite-Bnormal}, we have
\begin{equation}
\Omega^\mu{}_\nu v^\nu=0~,\qquad \Omega^{\mu\nu}\mathcal B_\nu=0~,\qquad N^{\mu\nu}\mathcal B_\nu=0~.
\end{equation}
Therefore, contractions of the vectors with any nonzero power of the vorticity vanish. The remaining nontrivial contractions, using \eqref{eq:finite-projected-B} and \eqref{eq:finite-Heval}, are
\begin{equation}
v^\mu\mathcal B_\mu=-\frac{\mathcal X}{2}~,\qquad v^2Q^{\mu\nu}\mathcal B_\mu\mathcal B_\nu=\frac{\mathcal X^2}{4}~,\qquad v^2P^{\mu\nu}\mathcal B_\mu\mathcal B_\nu=-\mathcal H~.
\end{equation}
All other quadratic contractions of the vectors either vanish or reduce to the above expressions. In particular,
\begin{equation}
v^2\mathcal B^2=\frac{\mathcal X^2}{4}-\mathcal H~.
\end{equation}
Since the tensorial data consist only of scalars, vectors and rank-two tensors, every complete metric contraction can be decomposed into products of traces of rank-two tensors and contractions of chains of rank-two tensors between two vectors. The above identities reduce every such contraction to a polynomial in $\mathcal X$, $\mathcal Y$ and $\mathcal H$ denoted by
\begin{equation}
\mathbb{R}[\mathcal{X},\mathcal{Y},\mathcal{H}]~.    
\end{equation}
In the sector invariant under separate reflections of the tangent and normal rotation planes, Levi-Civita tensors can only contribute in parity-even combinations, which reduce to contractions of the corresponding metrics and projectors.

The reduction also preserves the derivative grading. The tensors $v^\mu$, $Q^\mu{}_\nu$, $P^\mu{}_\nu$ and $N^\mu{}_\nu$ carry no derivatives, whereas $\Omega^\mu{}_\nu$ carries one derivative and $\mathcal B_\mu$ and $v^2\mathcal S$ carry two derivatives. The identities in subsection~\ref{app:finite-closure} preserve this counting at arbitrary derivative order. Consequently,
\begin{equation}
\deg\mathcal X=\deg\mathcal Y=1~,\qquad \deg\mathcal H=2~,
\end{equation}
where one unit of degree corresponds to two derivatives. Therefore, at derivative order $2q$, all parity-even local Weyl-invariant scalars are generated by the monomials
\begin{equation}
\label{eq:finite-homogeneous}
\mathcal X^a\mathcal Y^b\mathcal H^c=\beta^{2q}U^aV^b\Hang^c~,\qquad a+b+2c=q~,\qquad a,b,c\geq0~.
\end{equation}
Since the three generators are themselves realized by the local Weyl-invariant scalars in \eqref{eq:three-local-invariants}, every monomial in \eqref{eq:finite-homogeneous} is an admissible local scalar. Thus, we obtain
\begin{equation}
\label{eq:finite-complete}
\mathcal I_\Sigma=F(\mathcal X,\mathcal Y,\mathcal H)=\sum_{a,b,c\geq0}C_{abc}\mathcal X^a\mathcal Y^b\mathcal H^c~.
\end{equation}
It remains to establish the independence of these monomials at each derivative order. At order $2q$, after extracting the overall factor $\beta^{2q}$, the monomials in \eqref{eq:finite-homogeneous} take the form
\begin{equation}
\label{eq:finite-polys}
U^{q-b-2c}V^b\Hang^c=\big(1+\ompa^2\big)^{q-b-2c}\big(\ompe^2\big)^b\big(\ompa^2\big)^c~,\qquad b+2c\leq q~.
\end{equation}
For a fixed value of $b$, the highest degree in $\ompa^2$ of these polynomials is
\begin{equation}
\deg_{\ompa^2}\left[\big(1+\ompa^2\big)^{q-b-2c}\big(\ompa^2\big)^c\right]=q-b-c~.
\end{equation}
Distinct values of $c$ therefore give polynomials of different highest degrees and are linearly independent. Moreover, different values of $b$ are distinguished by their powers of $\ompe^2$. Thus, the monomials in \eqref{eq:finite-homogeneous} constitute an independent basis at each derivative order.

Counting the allowed values of $b$ and $c$, we obtain
\begin{equation}
\label{eq:finite-count}
N_{\rm EFT}(q)=\sum_{c=0}^{\lfloor q/2\rfloor}(q-2c+1)=\left\lfloor\frac{(q+2)^2}{4}\right\rfloor~,\qquad \sum_{q=0}^{\infty}N_{\rm EFT}(q)x^q=\frac{1}{(1-x)^2(1-x^2)}~.
\end{equation}
This reproduces \eqref{eq:Hilbert} and establishes the completeness and graded independence of the local Weyl-invariant data used in \eqref{eq:analyticlocal}.

\bibliographystyle{JHEP}
\bibliography{reference}

\end{document}